\documentclass[twocolumn,trackchanges]{aastex701}

\usepackage{amsmath}

\begin{document}



\title{Prospects for Exoplanet Atmospheric Characterization with the Proposed 13.7 m National Large Optical–Infrared Telescope (NLOT)}

\author[]{Spandan Dash}
\affiliation{Université Paris Cité, Institut de physique du globe de Paris, CNRS, F-75005 Paris, France}
\email{dash@ipgp.fr}

\author[]{Dwaipayan Dubey}
\affiliation{Universitäts-Sternwarte, Fakultät für Physik, Ludwig-Maximilians-Universität München, Scheinerstr. 1, D-81679 München, Germany}
\affiliation{Exzellenzcluster `Origins’, Boltzmannstr. 2, D-85748 Garching, Germany}
\email{2014dwaipayan@gmail.com}

\author[]{Liton Majumdar}
\affiliation{Exoplanets and Planetary Formation Group, School of Earth and Planetary Sciences, National Institute of Science Education and Research, Jatni 752050, Odisha, India}
\affiliation{Homi Bhabha National Institute, Training School Complex, Anushaktinagar, Mumbai 400094, India}
\email{dr.liton.majumdar@gmail.com}

\begin{abstract}

The proposed 13.7\,m National Large Optical--Infrared Telescope (NLOT) at Hanle, India, would be the largest optical-infrared telescope in the Eastern Hemisphere, filling a geographical gap in high-resolution cross-correlation spectroscopy (HRCCS) of exoplanet atmospheres. We present \texttt{nlotsim}, a fast, open-source optimistic detectability calculator, and use it to predict which confirmed exoplanets are accessible to a near-infrared \'echelle spectrograph ($R = 60{,}000$, 5\% throughput) on NLOT. Of 6451 confirmed planets, 5308 are observable below airmass 2 from Hanle; 3600 have at least one observable transit and 1847 an observable dayside window per year. Assuming photon-limited noise and 1000 resolved $K$-band lines, 131 planets reach $\mathrm{SNR} > 5$ in a single transit and 268 in a single 4\,h dayside observation, dominated by hot and ultra-hot Jovians. Observing every qualifying event within a year raises these upper limits to 519 and 502, including 117 sub-Neptunes in transmission. End-to-end $YJHK$-band transit simulations of three such planets, generated with \texttt{Ratri} and analysed with \texttt{Upamana}, recover injected signals for all three planets. A single partial transit of WASP-76\,b yields independent detections of H$_2$O and CO, two transits of WASP-77\,A\,b a clear H$_2$O detection, and four transits of the warm Neptune HAT-P-11\,b detections of both CH$_4$ and NH$_3$. Combining nights sharpens detections, extending NLOT's reach into the sub-Jovian regime. Free-chemistry retrievals tightly constrain the abundances for all detected molecules in all three planets, but several discrepancies between retrieved and injected parameters highlight issues that can also crop up during analysis of real datasets. NLOT would thus provide the Eastern Hemisphere with a competitive HRCCS facility, complementing the upcoming extremely large telescopes.

\end{abstract}


\section{Introduction}
For close-in exoplanets, the planet's radial velocity changes by several to tens of km\,s$^{-1}$ over a single night, whereas telluric and stellar absorption lines remain essentially stationary, shifting by less than one resolution element. Once these quasi-stationary contributions are removed by a detrending procedure, the planetary signal can be isolated from the residual, typically photon-dominated, noise. Each detrended exposure is then cross-correlated with a Doppler-shifted spectral template, and the cross-correlation signal is traced across exposures to recover the planet's orbital motion. This technique, high-resolution cross-correlation spectroscopy (HRCCS; $R \gtrsim 25{,}000$), has become a cornerstone of ground-based detection and characterisation of exoplanet atmospheres over the past decade \citep{snellen2010orbital, brogi2012signature, rodler2012weighing, de2013detection, birkby2013detection, hawker2018evidence, cabot2019robustness, guilluy2022gaps, basilicata2024gaps, cheverall2026ground}. Early studies focused on detecting molecular and atomic species. The subsequent development of cross-correlation-to-likelihood frameworks \citep{brogi2019retrieving, gandhi2019hydra, gibson2020detection} now enables robust retrievals of pressure--temperature (P-T) profiles and chemical abundances (or upper limits), both from high-resolution data alone and from joint analyses with space-based low-resolution spectra \citep{smith2024combined}.
\\
\begin{figure*}
    \centering
    \includegraphics[width=\linewidth]{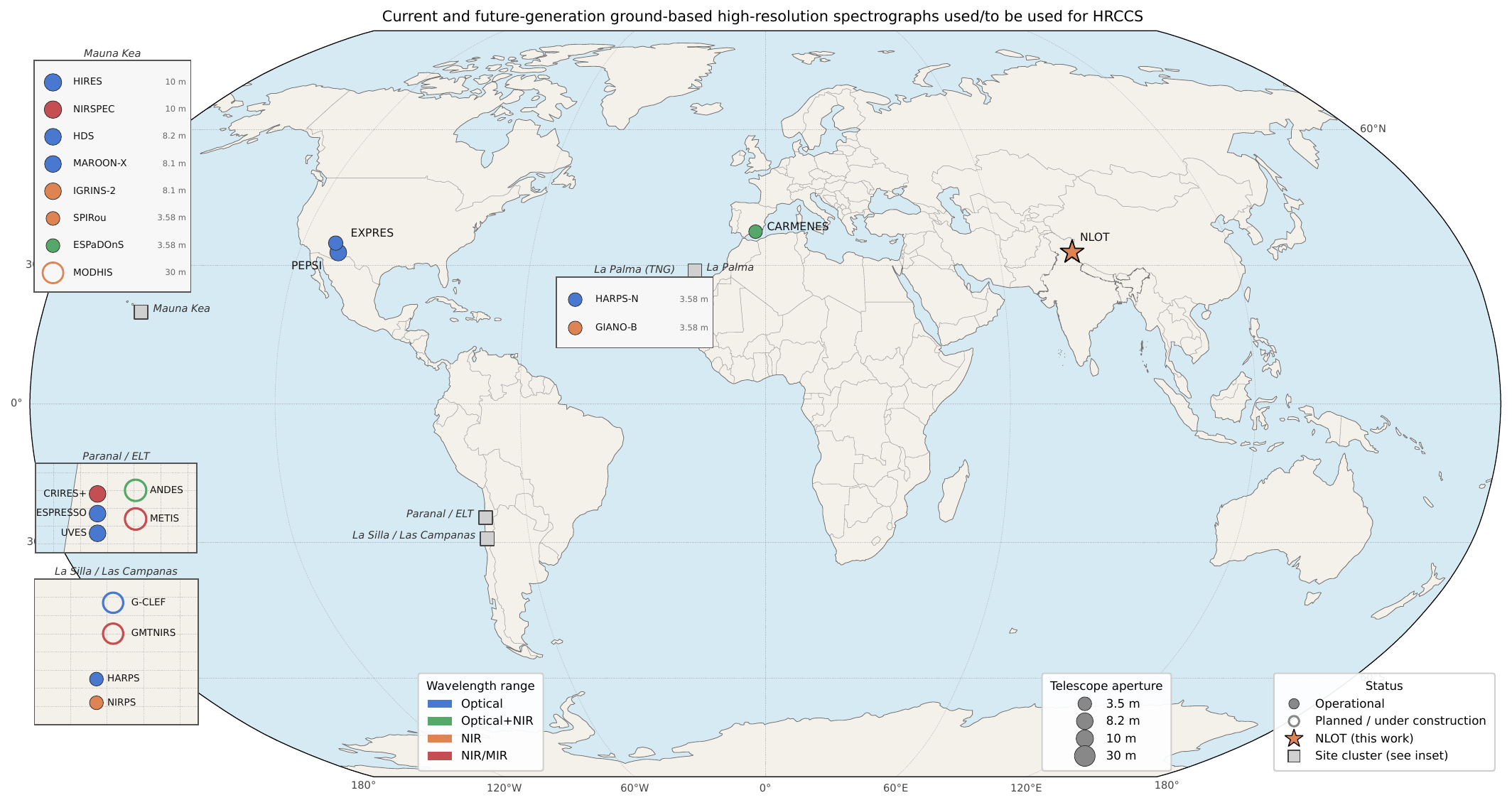}
    \includegraphics[width=\linewidth]{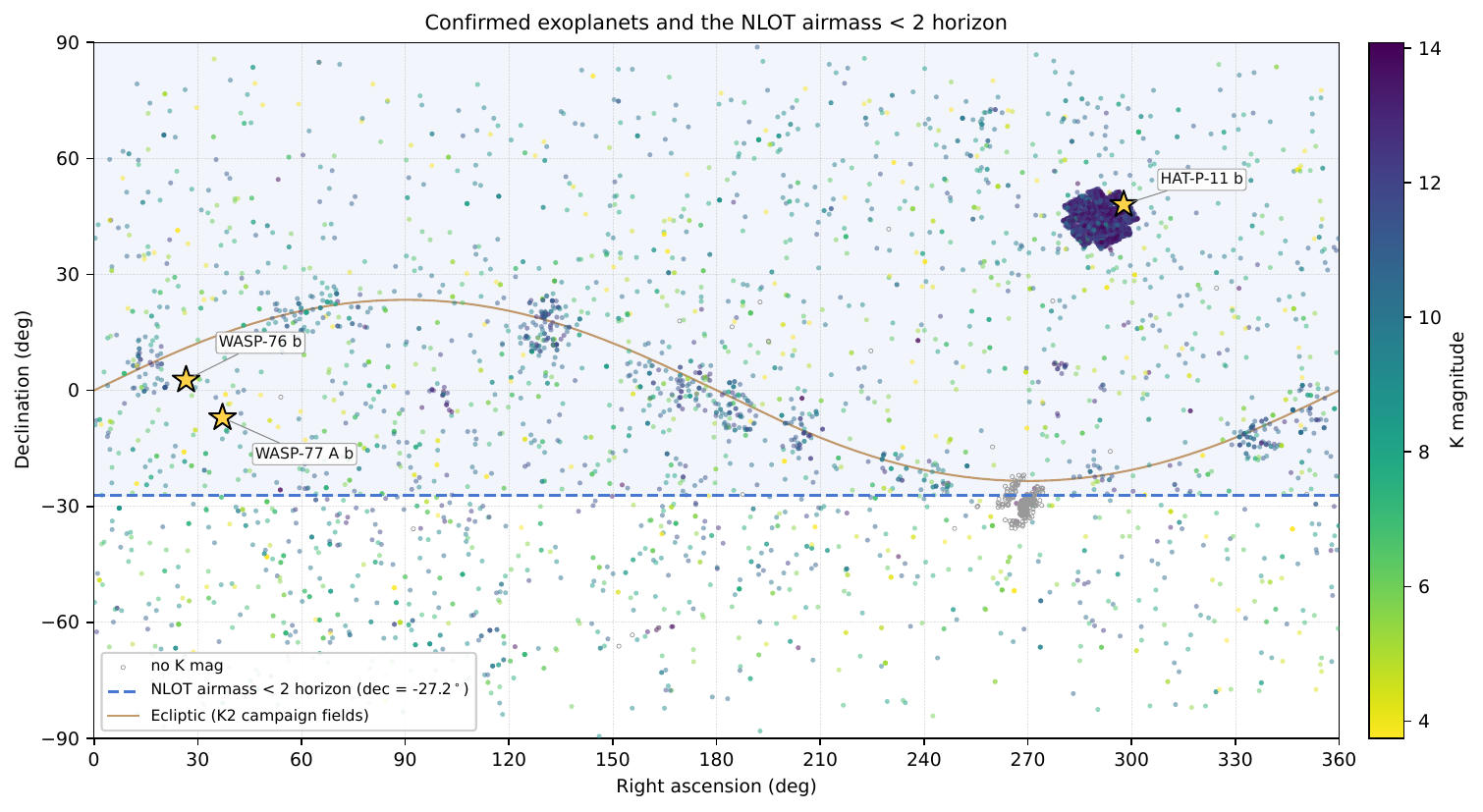}
    \caption{(Top) Location of the most commonly used spectrographs for HRCCS analysis. The list is based on Table 1 in \citet{snellen2025exoplanet} (all references therein), except for the IGRINS-1 instrument which has since been shifted from its original location in 2024. (Bottom) The visibility window in declination of exoplanet targets from the location of NLOT for the list of confirmed exoplanets. We choose an airmass upper limit of 2.0 corresponding to a minimum altitude of 30$^\circ$ above the horizon at Hanle. Please see Figure \ref{fig:visplotclass} to see the same plot with for each planet class defined in Section \ref{pscompars}.}
    \label{fig:worldspectrographs}
\end{figure*}
\\
The SNR achievable with HRCCS depends on the brightness of the host star, the collecting area and throughput of the telescope and instrument, and the simultaneous wavelength coverage, which sets how many planetary lines contribute to the cross-correlation. The first HRCCS detections were obtained with CRIRES on the 8.2\,m Very Large Telescope (VLT). Since then, many detections have come from spectrographs with broad simultaneous wavelength coverage on 3-4\,m-class telescopes, as well as from broadband instruments on 8\,m-class telescopes. Figure~\ref{fig:worldspectrographs} shows the locations of the spectrographs most commonly used for HRCCS. These facilities have been used to characterise the atmospheres of ultra-hot Jupiters \citep{pino2022gaps}, hot Jupiters \citep{brogi2019retrieving, line2021solar, smith2024combined}, and sub-Saturns, Neptunes and sub-Neptunes \citep{lafarga2023hot, dash2024constraints, basilicata2024gaps, kanumalla2024igrins, parker2025limits}, and to search for atmospheres on super-Earths \citep{rasmussen2023nondetection}. The next generation of facilities, the Extremely Large Telescope (ELT; ANDES and METIS), the Giant Magellan Telescope (GMT; G-CLEF) and the Thirty Meter Telescope (TMT; MODHIS), all shown in the top panel of Figure~\ref{fig:worldspectrographs}, will combine very large apertures with broad wavelength coverage to reach smaller and cooler planets whose signals lie beyond the reach of current instruments.
\begin{figure}
    \centering
    \includegraphics[width=\linewidth]{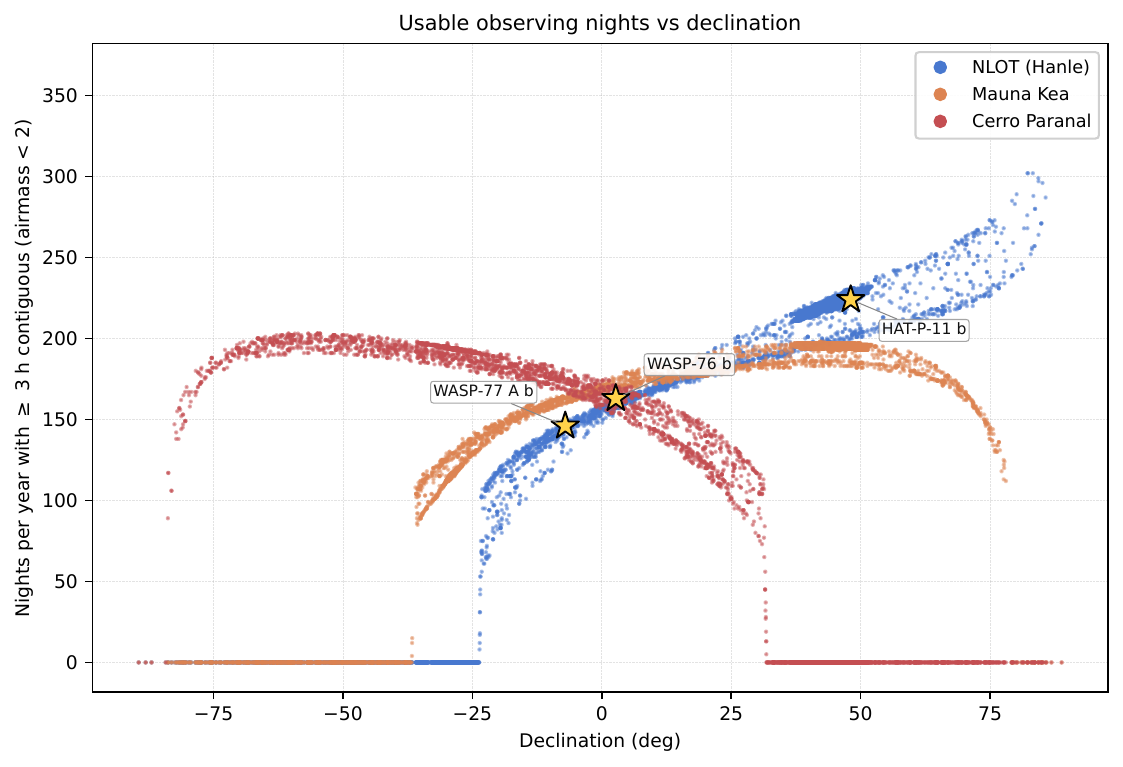}
    \caption{The comparison of visibilities for all confirmed exoplanets throughout the year from Hanle with the visibilities computed at Mauna Kea and Cerro Paranal - the locations of most HRCCS spectrographs in the Northern and Southern hemispheres respectively. We choose to plot only those targets that are visible continuously above the 30$^\circ$ horizon for at least 3\,hours. Both Hanle and Mauna Kea capture the densely populated Kepler field as seen in the bottom panel in Figure \ref{fig:worldspectrographs}, with Hanle having 30 more observing windows per year in that declination range. The spread in number of nights for the same declination for each location represents a seasonal effect (with the number of hours before and after astronomical twilight being higher in the winter), which is modulated by the right ascension (RA) of exoplanetary systems.}
    \label{fig:decwithloc}
\end{figure}
However, the distribution of current generation of spectrographs demonstrated to be HRCCS-capable leaves a noticeable geographical gap in the Eastern Hemisphere (top panel of Figure~\ref{fig:worldspectrographs}), particularly in the near-infrared, and few facilities planned for the coming decade will fill it. This gap is particularly relevant to the Indian astronomical community. Although India is a partner in the Thirty Meter Telescope (TMT) consortium, the community has historically had limited access to data from large-aperture telescopes, and most optical-infrared facilities within the country are in the 1-4\,m class \citep{anupama202210}. To address this and to strengthen India's participation in the TMT, the National Large Optical-Infrared Telescope (NLOT) was initially envisaged as a 10\,m-class facility \citep{anupama202210, Manoj25}, and the concept has since been upgraded to a 13.7\,m telescope.\footnote{NLOT project overview: \url{https://www.iiap.res.in/projects/nlot/overview/}.} Several studies have already explored key aspects of the telescope and its instrumentation, including optical designs for the segmented primary mirror \citep{padikal2024optical}, measurements of atmospheric dispersion at Hanle to inform the design of atmospheric dispersion correctors \citep{bestha2025atmospheric}, and the design of a Multi-Object Integral Field Spectrograph (MO-IFS) covering 0.3-1\,$\mu$m at a maximum resolving power of $R \sim 2700$ \citep{singh2026optical}.

With its large aperture (exceeding the 8.2\,m of a VLT unit telescope) and a proposed simultaneous wavelength coverage of 0.3-2.5\,$\mu$m (in contrast to CRIRES+, which observes a single band at a time), NLOT could enable atmospheric characterisation of a wide range of exoplanets, from super-Jovians down to sub-Jovians. Fibre-fed \'echelle spectrographs, existing and proposed, have been studied for 1-3.6\,m telescopes in India \citep{chakraborty2008prl, chakraborty2018paras, pandey2019high, bestha2025}, but no quantitative assessment of exoplanet atmospheric detectability has yet been made for NLOT, particularly in the near-infrared, where the strongest molecular bands lie. In this study, we address this gap. Without proposing a specific instrument design, which we defer to future work, we introduce a new simulator, \texttt{nlotsim}, which uses the configurations of existing spectrographs to predict the visibility and best-case atmospheric detectability, in both transmission and emission, of every confirmed exoplanet with a high-resolution spectrograph on NLOT. We apply it in the $K$ band to the full catalogue of confirmed exoplanets to identify which planet classes would be accessible for detection and characterisation. We then test these predictions with close-to-realistic $YJHK$-band simulations of transit observations from Hanle for three well-studied planets that span a range of predicted detectability: the ultra-hot Jupiter WASP-76\,b, the hot Jupiter WASP-77\,A\,b, and the Neptune-sized sub-Jovian HAT-P-11\,b. For each planet, we assess both the detectability of its atmosphere and how well free-chemistry retrievals recover the injected atmospheric properties. Each is observable for more than 3\,h on more than 100 nights per year from Hanle (bottom panel of Figure~\ref{fig:worldspectrographs} and Figure~\ref{fig:decwithloc}), so a high-resolution spectrograph on NLOT could observe each of them repeatedly within a large observing campaign. Section~\ref{methods} describes \texttt{nlotsim} and our simulation and analysis framework, Section~\ref{results} presents the population-level predictions and the end-to-end simulations, Section~\ref{discussion} compares the two and discusses the limitations, and Section~\ref{conclusion} summarises our conclusions.

\section{Methods} \label{methods}
\begin{figure*}
    \centering
    \includegraphics[width=\linewidth]{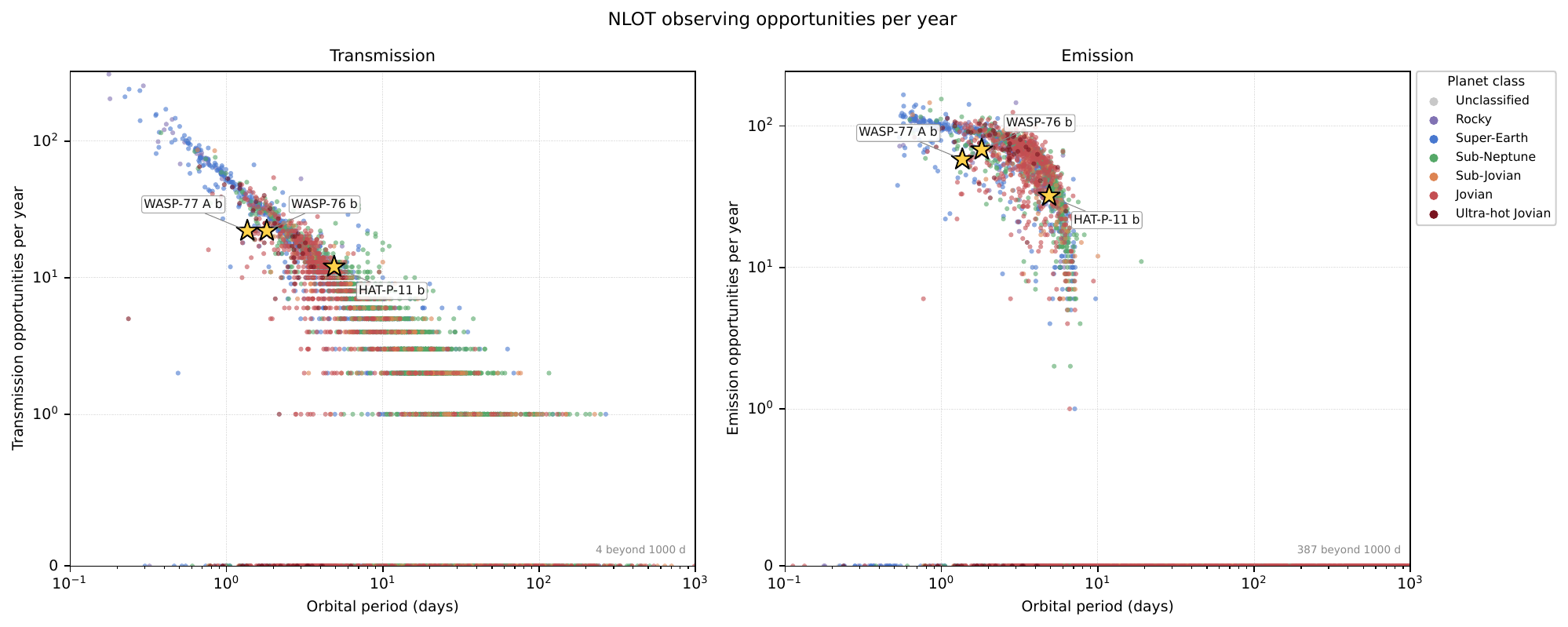}
    \caption{Number of observing opportunities per year from Hanle for observing exoplanets in (Left) transmission and (Right) emission. For transiting exoplanets, a contiguous observing block at night needs to cover at least 50\% of the transit of the planet with an additional 30\,minute out-of-transit baseline. For exoplanets that can be observed in emission, we consider a coverage between orbital phases of 0.3-0.45 and 0.55-0.70, which are between the two quadrature points but without considering the duration of an occultation. The threshold for exoplanets in emission needs to happen in $\geq$2\,hour observing blocks with the maximum velocity separation found from a 4\,hour observing block. Both methods of observation showcase a larger number of observing opportunities for short-period exoplanets, as expected.}
    \label{fig:eventplots}
\end{figure*}
\subsection{Obtaining and categorising our exoplanet sample} \label{pscompars}
To get a list of all the confirmed exoplanets to date, we query the TAP service at the NASA Exoplanet Archive \citep{akeson2013nasa,christiansen2025nasa} and download the PSCompPars list \citep{PSCompPars}. We adopt the five-class scheme for classifying exoplanets proposed in \citet{kopparapu2018exoplanet} based on the radius of exoplanets: rocky (0.5-1\,$R_{\oplus}$), super-Earths (1-1.75\,$R_{\oplus}$), sub-Neptunes (1.75-3.5\,$R_{\oplus}$), sub-Jovians (3.5-6.0\,$R_{\oplus}$) and Jovians ($\geq$6\,$R_{\oplus}$), and add another exoplanet class for ultra-hot Jovians for those Jovian exoplanets which have equilibrium temperatures $\geq$2000\,K \citep{snellen2025exoplanet} and tend to have thermal inversions and hence show emission lines. The boundaries for this system are based on the lower limit for a rocky planet to retain an atmosphere in \citet{zahnle2017cosmic}, the radius value for the radius-gap dividing the population of super-Earths and sub-Neptunes in \citet{fulton2017california}, and the lower limit for Jovians also proposed in \citet{fulton2017california}. However, we do not use the upper limit of 14.3\,$R_{\oplus}$ for Jovians as used in \citet{kopparapu2018exoplanet} since we find that it excludes a few inflated exoplanets from our downloaded sample. This system is then used to classify the downloaded list of confirmed exoplanets, and their number-wise distributions in RA and Dec with the visibility cut-off for Hanle is plotted in Figure \ref{fig:visplotclass}. We see that all exoplanet classes are well represented above the adopted 30$^{\circ}$ altitude (or airmass $<$2) limit.

\subsection{Observability simulator for NLOT \footnote{Available at: https://github.com/dashspandan/nlotsim with an interactive simulator at https://nlotsim.streamlit.app/}} \label{nlotsim}
\subsubsection{Visibility simulation} \label{vis}
To calculate the altitude above the horizon for any exoplanet from Hanle throughout a custom year starting 1 January 2027\footnote{We sample at 10\,minute intervals and convert the time series into an astropy object to easily convert to Julian Dates.}, we use the formula (see Equation 13.6 in \citet{meeus1991astronomical}):
\begin{equation}
    \sin a = \sin\delta \sin\Phi + \cos\delta \cos\Phi \cos H, \label{altitude}
\end{equation}
where $a$ is the altitude, $\delta$ is the declination of the star hosting the exoplanet, $\Phi$ is the latitude of the site at Hanle (32.78$^\circ$ N converted to radian), $H$ is the hour angle at the time of observation and $\alpha$ is the right ascension of the star hosting the exoplanet. $H$ is calculated as:
\begin{equation}
    H = \mathrm{LST} - \alpha,
\end{equation}
where LST is the local mean sidereal time. LST is calculated as a correction from the mean sidereal time at Greenwich ($\theta_0$), which is related to the Julian Date (JD) of the observation as follows (see Equation 12.4 in \citet{meeus1991astronomical}):
\begin{multline}
    \theta_0 = 280.46061837 + \\
    360.98564736629\,(JD - 2451545)\\
               + 3.87933\times10^{-4} T^2 - T^3/38710000.
\end{multline}
where $T = (JD - 2451545)/36525$. We first convert $\theta_0$ into radians and then the LST is computed as:
\begin{equation}
    \mathrm{LST} = (\theta_0 + \Lambda) \bmod 2\pi,
\end{equation}
where $\Lambda$ is the longitude of the site at Hanle (78.97$^\circ$E converted to radians).

\subsubsection{Number of opportunities throughout the year} \label{nightnumber}
With the visibility of each exoplanet now calculated, we apply two cut-offs to select for viable planets. The first cut-off is for the exoplanet to lie above an altitude ($a$) of 30$^{\circ}$ above the horizon corresponding to an airmass upper limit of 2. The second cut-off is that this event needs to happen when it is night at the observatory location. For finding out when it is night at the observatory, we need to know the altitude of the Sun. For this, we use a low-precision solar RA and Dec calculation formula from \citet{michalsky1988astronomical}:
\begin{eqnarray}
    \alpha_\odot = \arctan2(\cos\epsilon \sin\lambda, \cos\lambda)\\
    \delta_\odot = \arcsin(\sin\epsilon \sin\lambda),
\end{eqnarray}
where $\epsilon = 23.439 - 4\times10^{-7} n$ (for obliquity of the ecliptic), $\lambda = L + 1.915\sin g + 0.020\sin 2g$ (for ecliptic longitude), $g = 357.528 + 0.9856003 n$ (for mean anomaly), $L = 280.460 + 0.9856474 n$ (for mean longitude), and $n = JD - 2451545$. $\alpha_\odot$ and $\delta_\odot$ are then used in Equation \ref{altitude} to calculate the Sun's altitude ($a_{\odot}$) above or below the horizon from Hanle at any given date. Astronomical night is defined by $a_{\odot}<-18^\circ$ and thus a good visible window is the time when the stellar host of an exoplanet target is above the airmass limit simultaneously when the Sun is below the astronomical twilight altitude. During the night, the Moon's proximity to the target star can also hamper observations, but for the ease of calculations we do not include the effect of the Moon here.
\\
\\
We impose two further constraints which arise from observational requirements for HRCCS analysis. The first criterion is that the observing block for exoplanets should be long enough to get sufficient spectra to enable efficient detrending of the high-resolution dataset. For observations in emission, we take an ad hoc 2\,hour block as a minimum requirement. For transmission, recent studies \citep{cheverall2026ground, dash2026probing} have found that even if part of a transit is captured, a good detrending of data using Singular Value Decomposition (SVD) methods used in literature can be accomplished if there are enough out-of-transit exposures captured. This motivates us to take the duration of a transit block as at least 50\% of the transit duration of an exoplanet $+$ 30\,min of out-of-transit baseline.
\\
\\
The second criterion is that the exoplanetary radial velocity difference throughout the observation should exceed the velocity resolution of the ground-based spectrograph. To calculate the exoplanetary radial velocity of any exoplanet in our sample, we first calculate its semi-amplitude velocity ($K_P$):
\begin{equation}
    K_P = \frac{2\pi a}{P_P \sqrt{1-e^2}} \sin i,
\end{equation}
followed by the calculation of $v_P(t)$ as:
\begin{equation}
    v_P(t) = v_{\rm sys} - v_{\rm bary}(t)
             + K_P\{\cos[f(t)+\omega_P] + e\cos\omega_P\}.             
\end{equation}
$e$ is the exoplanetary orbital eccentricity, $P_P$ is the orbital period, $i$ is the orbital inclination, $a$ is the semi-major axis and $\omega_P$ is the argument of periastron of the planet, all of which are obtained from the downloaded data from the NASA Exoplanet Archive. We note that the NASA Exoplanet Archive uses $\omega_{\star}$ instead, which differs by $-\pi$ from our convention (where the ascending node has the exoplanet moving away from the observer), which is corrected before calculating $v_P$ (see \citealt{householder2022inconsistent} for a discussion). For simplicity, we set both $v_{\rm sys}$ (exoplanetary system systemic velocity) and $v_{\rm bary}(t)$ (barycentric radial velocity of the solar system) as 0. When calculating the difference in $v_P$ as we do in Equation \ref{diffeqn}, the first term cancels out as it is a constant, and the second term changes slowly during our observations over a few hours and thus only introduces a small offset. $f(t)$ is the true anomaly which is obtained from the mean anomaly ($M(t)$) and eccentric anomaly ($E(t)$) as:
\begin{eqnarray}
    f(t) = 2\arctan\!\left(\sqrt{\tfrac{1+e}{1-e}}\tan\tfrac{E}{2}\right),\\
    E(t) - e\sin E(t) - M(t) = 0,\\
    M(t) = 2\pi\phi(t) + M_{\rm tr}.
\end{eqnarray}
$M_{\rm tr}$ is the mean anomaly at inferior conjunction (orbital phase of 0), which is obtained by using $f_{\rm tr} = -\pi/2 - \omega_P$ and then inverting the previous equations. The orbital phase $\phi(t)$ can in turn be found from the date of the observation ($t_{\rm epoch}$) and the mid-transit date ($t_{\rm mid}$) of an exoplanetary system as:
\begin{equation}
    \phi(t) = \left[(t_{\rm epoch} - t_{\rm mid})/P_P\right] \bmod 1
\end{equation}
$t_{\rm mid}$ is generally available from the downloaded archive data, but if it is not available, we derive it from the time of periastron $t_{\rm peri}$ as:
\begin{equation}
    t_{\rm ic} = t_{\rm peri} + \frac{P}{2\pi} M_{\rm tr},
\end{equation}
where $t_{\rm ic}$ is the time of inferior conjunction, and is set as the mid-transit time ($t_{\rm mid}$) for a transiting planet. All times mentioned here are first converted to a BJD\_TDB system before using these equations.
\\
\begin{figure*}
    \centering
    \includegraphics[width=\linewidth]{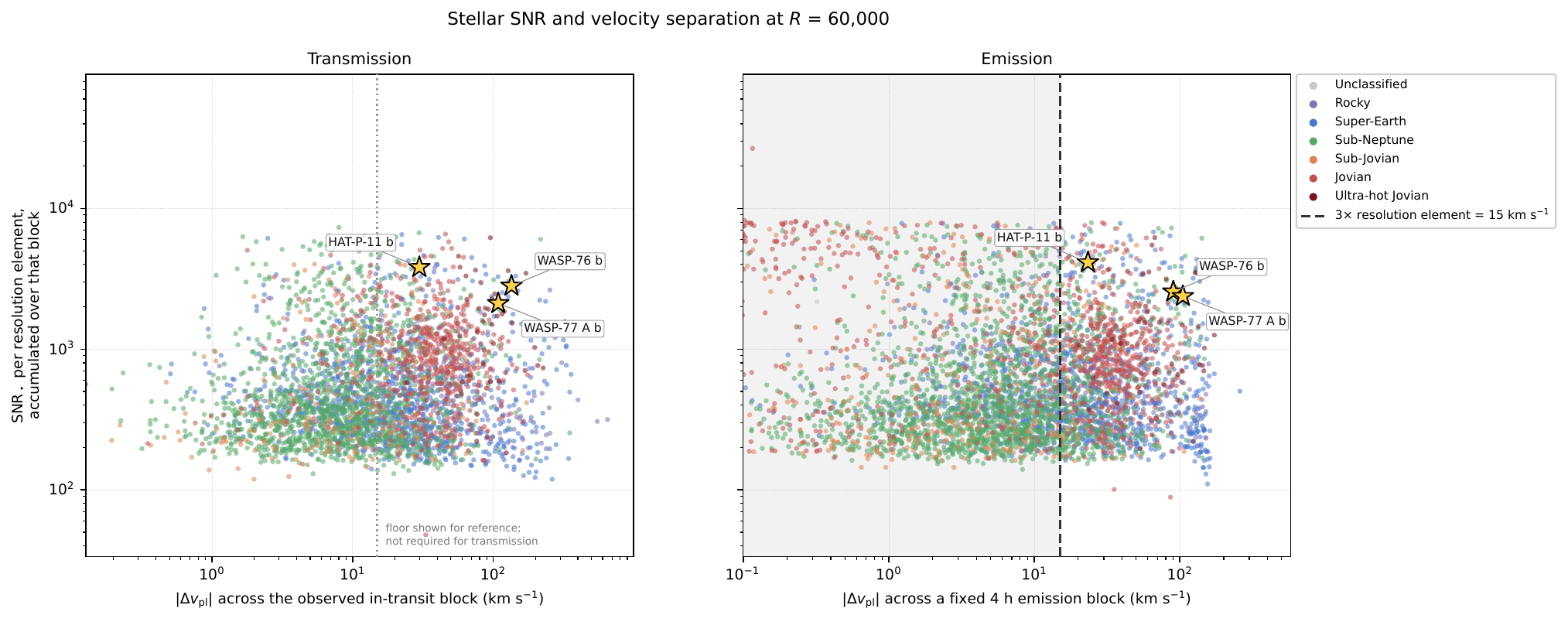}
    \caption{SNR$_\star$ versus best-case $|\Delta v_{\rm pl}|$ for the host stars of all confirmed exoplanets using observability criteria for (left) transmission and (right) emission blocks. The best systems fulfilling the requirements of high photon counts as well as a high-velocity difference for the planet during an observation are systems with hot Jovians.}
    \label{fig:snrstarplot}
\end{figure*}
\\
Thus, for the second criterion, we evaluate the change in exoplanetary velocity over an observation block (extending from $\phi_1$ to $\phi_2$) as:
\begin{equation}
    |\Delta v_{\rm pl}| = |v_P(\phi_2) - v_P(\phi_1)|. \label{diffeqn}
\end{equation}
For transmission observations, \citet{cheverall2024feasibility} and \citet{dash2026probing} have found that even long-period exoplanets can still be detected if there is a sufficient amount of out-of-transit baseline. But for emission observations, \citet{hong2025velocity} have noted the necessity of having a velocity spread greater than 3$\times$ the velocity resolution limit for proper detrending of observations without the exoplanetary signal being lost. Hence, for such observations, we use a cut-off threshold of:
\begin{equation}
    |\Delta v_{\rm pl}| > 3 \times \frac{c}{\mathrm{R}},
\end{equation}
where we assume a nominal resolution of 60000 for the proposed spectrograph at NLOT. We find the maximum $|\Delta v_{\rm pl}|$ over a 4\,hour block for emission observations (with a minimum observing block of 2\,h) between the orbital phases 0.3-0.45 and 0.45-0.7 and excluding the phases between 0.45-0.55 to remove the effect of a possible occultation where the exoplanet dayside is not visible. This maximum $|\Delta v_{\rm pl}|$ is set that as the velocity spread after comparing it against the minimum velocity spread threshold. The exoplanets then selected using all of our criteria presented in this subsection are shown in Figure \ref{fig:eventplots}. As expected, the ultra-short and short period exoplanets have more opportunities throughout the year. However, what we also need is whether the signal received from these exoplanets can be observed meaningfully either within each particular observation block, or within a large observing campaign throughout the year.

\subsubsection{Signal-to-noise for all exoplanets} \label{detthresh}
Assuming perfect removal of telluric contamination and a stellar photon dominated noise regime, the signal-to-noise for a planetary spectrum ($\mathrm{SNR}_{\rm planet}$) can be obtained using the formula \citep{snellen2015combining,birkby2018exoplanet,hong2025velocity}:
\begin{equation}
    \mathrm{SNR}_{\rm planet} = \left(\frac{S_p}{S_\star}\right)
                                \mathrm{SNR}_\star \sqrt{N_{\rm lines}}, \label{snrpl}
\end{equation}
where $S_p/S_\star$ is the planet-to-star signal ratio, $\mathrm{SNR}_\star$ is the total signal-to-noise for the host star over an observing block (thus by combining all exposures), and $N_{\rm lines}$ is the number of detected lines in a particular observational wavelength range, which we ad hoc assume as 1000 for all exoplanets. In the photon dominated limit, we can find $\mathrm{SNR}_\star$ during a single observing block through the relation:
\begin{equation}
    \mathrm{SNR}_\star = \sqrt{N_\gamma},
\end{equation}
where,
\begin{equation}
    N_\gamma = n_0\,10^{-K/2.5}\, A\, \eta\, \Delta\lambda\, t_{\rm exp}N_\mathrm{exp}.
\end{equation}
In the above equation, we use the $K$-band magnitude (specifically at 2.159\,$\mu$m) for a star to estimate the total number of photons falling on a detector at NLOT with telescope size $A$ (121\,m$^2$, assuming that the full aperture would not be available to collect light), a constant instrumental throughput $\eta$ (assumed to be 0.05\footnote{This is higher than that of GIANO's throughput of around 0.01-0.03 in the Y to K bands, but is close to the throughput of SPIRou in the H and K bands.}) and $\Delta\lambda$ being the size of the resolution element. We approximate $\Delta\lambda$ (in $\AA$) as:
\begin{equation}
    \Delta\lambda = 21590/\mathrm{R}.
\end{equation}
$n_0$ is the photon flux density for Vega calculated and set from the K-band flux density at that particular wavelength from \citet{cohen2003spectral}. $t_{\rm exp}$ is the exposure time and is calculated as:
\begin{equation}
    t_{\rm exp} = \min\left(t_{\max},\;
                  t_{\rm sat},
                  t_{\rm smear} \right).
\end{equation}
$t_{\max}$ is the maximum exposure time set (500\,s), $t_{\rm sat}$ is the time needed to saturate the CCD pixels assuming a full well capacity of 140000\,$e^-$ divided equally among 2 pixels assumed to be comprising a resolution element, and $t_{\rm smear}$ is the time-span beyond which smearing effects need to be considered for the exoplanet i.e. the change in velocity of an exoplanet should not be larger than the velocity resolution element during an exposure. $N_\mathrm{exp}$ is the total number of exposures taken during an observing block which can be found from the relation:
\begin{equation}
    N_\mathrm{exp} = \frac{T_\mathrm{block}}{t_\mathrm{exp}+t_\mathrm{readout}},
\end{equation}
where $T_\mathrm{block}$ is the total observing time during the block in seconds and $t_\mathrm{readout}$ is the readout overhead assumed to be 60\,s as for GIANO. Taking all these quantities into consideration, the SNR$_\star$ plot is shown in Figure \ref{fig:snrstarplot}.
\\
\begin{figure*}
    \centering
    \includegraphics[width=\linewidth]{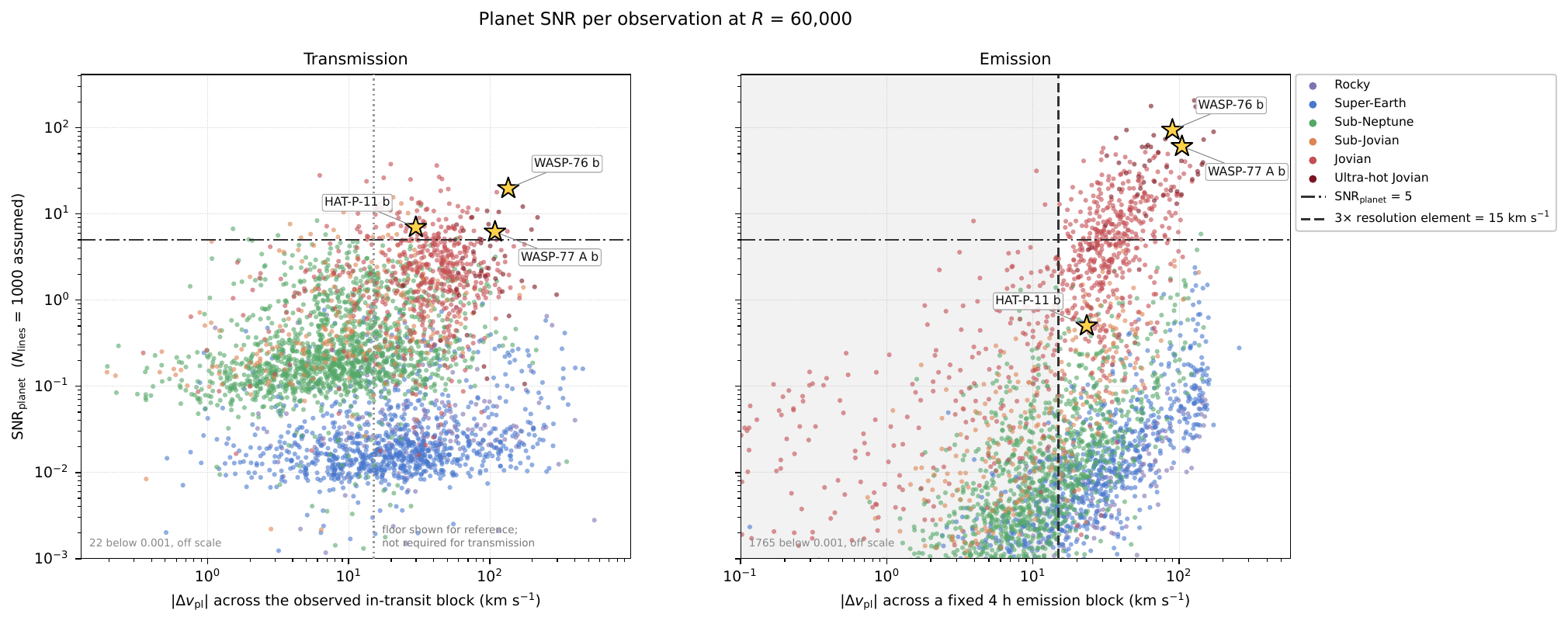}
    \includegraphics[width=\linewidth]{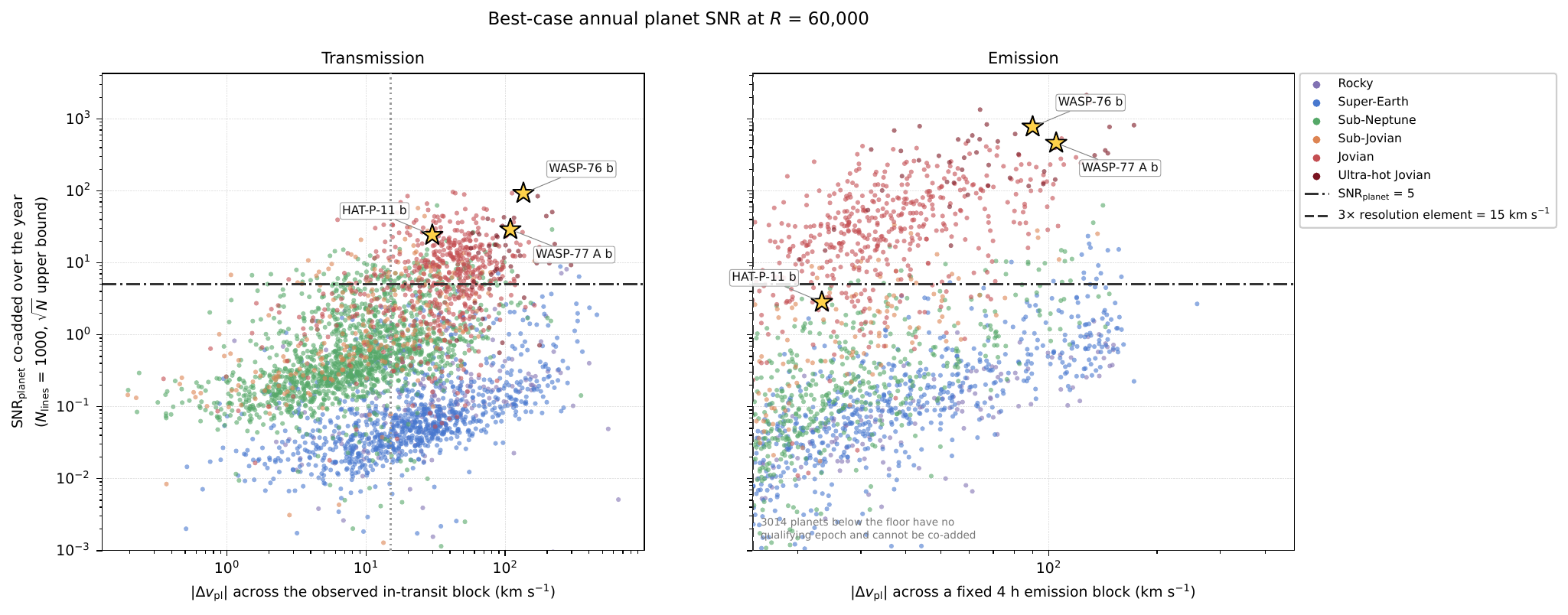}
    \caption{Best possible SNR$_{\mathrm{planet}}$ values versus $|\Delta v_{\rm pl}|$ for exoplanets observed in transmission (left panels) and emission (right panel) for (top) single observing blocks and (bottom) by scaling the SNR$_{\mathrm{planet}}$ by the square root of the number of transmission or emission opportunities available across a year of observation starting 1 January 2027.}
    \label{fig:snrplots}
\end{figure*}
\\
The $S_p/S_\star$ term is a measure of the signal contrast of an exoplanet signal compared to its host star, and is proportional to the atmospheric transit depth of the exoplanetary atmosphere in transmission, and the exoplanet to stellar flux ratio in emission. The equations for transmission and emission contrasts can be written as:
\begin{eqnarray}
    \bigg{(}\frac{S_p}{S_\star}\bigg{)}_\mathrm{T} = \frac{2\pi R_\mathrm{P} H}{\pi R_\star^2}, \mathrm{with}
    \qquad H = \frac{k T_{\rm eq}}{\mu g}\\
    \bigg{(}\frac{S_p}{S_\star}\bigg{)}_\mathrm{E} = \frac{F_p}{F_\star} = \left(\frac{R_p}{R_\star}\right)^2
                          \frac{B_\lambda(T_{\rm eq})}{B_\lambda(T_{\rm eff})}.
\end{eqnarray}
To calculate the scale height in transmission ($H$) we assume pure steam atmospheres for rocky exoplanets and super-Earths (mean molecular weight $\mu =$ 18), and a hydrogen-helium rich atmosphere ($\mu = 2.3$) for sub-Neptunes and beyond. $g$ is calculated from the exoplanetary mass ($M_\mathrm{P}$) and radius (R$_\mathrm{P}$) provided in the downloaded archive, and $k$ is the Boltzmann's constant. We use the values for stellar radii ($R_\star$) and exoplanetary radii, and the equilibrium temperature of the exoplanet ($T_\mathrm{eq}$) from the downloaded archive data to convert the scale height to the transmission contrast. 
\\
\\
For calculating the flux ratio in emission we take the equilibrium temperature and radii values for the exoplanet and the effective temperature ($T_\mathrm{eff}$) and radii values for the host star from the downloaded archive data. For both star and exoplanets, we use blackbody spectra calculated at that particular equilibrium or effective temperature as proxies. We note that the dayside temperature of an exoplanet can be much higher than its equilibrium temperature, so using the equilibrium temperature underestimates the flux received from the exoplanet. Similarly, the flux ratio is a continuum division, and hence carries no information about the depth of lines, and hence the ratio itself is an upper limit only. We do not ascertain which effect ultimately dominates, but caution that the emission contrast calculated here is more of an order-of-magnitude estimate. We point to Figure \ref{fig:scaleplots} to show the variation of transmission and emission contrasts for all the exoplanets accessible to NLOT. For emission, we calculate the contrasts at the same wavelength at each we find the SNR$_\star$ i.e. 2.159\,$\mu$m. We chose this value as the exoplanet is expected to be brighter at the longer wavelengths, thus providing an upper limit to the signal contrasts in emission. As expected, most close-in H$_2$-He dominated exoplanets have the best signal contrasts in transmission and emission among all exoplanets due to their larger scale height as well as higher equilibrium temperatures.
\\
\\
Combining the effect of all the terms described above then allows us to calculate the SNR$_{\mathrm{planet}}$ as shown in the top panel of Figure \ref{fig:snrplots}. This plot thus effectively acts as a target selection indicator for this instrument to plan for future HRCCS observations e.g. exoplanets that can have SNR$_\mathrm{planet}>5$ within an observation block, and will have a velocity change greater than the velocity resolution threshold (for emission observations specifically). To obtain the best possible signal-to-noise around the year (bottom panel in Figure \ref{fig:snrplots}, we multiply the SNR value by $\sqrt{N_\mathrm{events}}$, where $N_\mathrm{events}$ is the total number of observing opportunities as seen in Figure \ref{fig:eventplots}. We note that since each event will not showcase the same SNR$_\mathrm{planet}$ due to differing visibilities and qualities, the best-possible SNR$_\mathrm{planet}$ over a year is a strict upper limit.

\subsection{Atmospheric modelling and template generation} \label{models}

For the selected planets, WASP-76\,b, WASP-77\,A\,b, and HAT-P-11\,b, we follow the atmospheric modelling framework used in \citet{dubey2024comparative}, \citet{dubey2025quantified}, and \citet{dash2026probing}. We first compute one-dimensional, self-consistent pressure--temperature (PT) profiles with \texttt{petitCODE} \citep{molliere2015model,molliere2017modeling}, assuming radiative--convective and thermochemical equilibrium. These profiles are then coupled to the chemical kinetics model \texttt{VULCAN} \citep{tsai2017vulcan,tsai2021comparative} to obtain vertically varying molecular abundances, accounting for disequilibrium processes such as vertical mixing and photochemistry. The stellar and planetary parameters, elemental abundances, and chemical prescriptions are taken from the corresponding earlier studies.
\\
\\
The resulting P-T and molecular volume-mixing-ratio profiles are passed to \texttt{petitRADTRANS} \citep{molliere2019petitradtrans, molliere2020retrieving, 2024JOSS....9.5875N} to generate line-by-line transmission spectra with \texttt{lbl\_sampling} set to 10. The opacity treatment includes the relevant molecular absorbers (including H$_2$), H$_2$--H$_2$ and H$_2$--He collision-induced absorption, and Rayleigh scattering by H$_2$ and He, following our previous studies \citep{dubey2024comparative, dubey2025quantified}. These high-resolution spectra serve as the planetary templates supplied to \texttt{Ratri}, which convolves down and broadens the templates to the instrumental resolution using a Gaussian kernel, followed by Doppler-shifting and injecting the atmospheric transmission signal into synthetic, time-resolved observations using the assumed NLOT instrumental configuration and orbital configurations of the exoplanet. The treatment of the simulated observations and subsequent HRCCS analysis are described in the following subsections.

\subsection{Synthesis of nights of observations}
We use the open-source simulator \texttt{Ratri} \footnote{https://github.com/dashspandan/Ratri}\citep{dash2025detectability,dash2026probing} to synthesise close-to-realistic nights of observations for each exoplanet in the infra-red. This wavelength range is one where most molecular ro-vibrational transitions lie and has been used predominantly to detect molecules using HRCCS. We use the expected position of NLOT at Hanle as shown in Figure \ref{fig:worldspectrographs} as the site of observation. 
\\
\\
While NLOT is also expected to have an optical arm, we currently do not incorporate the optical segment in this study as we are only interested in detection of the most common molecular features (instead of atomic features). For the infra-red region, in the absence of any pre-provided CCD or resolution configuration for the spectrograph on the NLOT, we assume a similar CCD and throughput configuration as that of GIANO \footnote{The peak value of these throughputs is lower than the flat value assumed in the optimistic analysis by about a factor of 1.4, thus providing a conservative estimate of detectability.} \citep{gandhi2020seeing}, which also has a wide wavelength coverage of the \emph{Y, J, H} and \emph{K} bands (0.95--2.45\,$\mu$m), and assume a nominal resolution of 60,000 (higher than GIANO's 50,000). The read-out noise (5\,e$^{-}$ per exposure) and dark-current noise (0.05\,e$^{-}$\,s$^{-1}$) values are also kept the same as that of GIANO values \citep{claudi2016giarps}. The sky noise is also incorporated as in \citet{dash2026probing} from the sky emission flux values provided in the ESO SkyCalc \citep{noll2012atmospheric,jones2013advanced} output files. These files are also used to calculate the time varying transmission profile of the Earth's atmosphere as in \citet{dash2025detectability} and the Precipitable Water Vapour (PWV) values needed for this calculation are sampled from a log-normal distribution (which is expected at most sites, see \citet{foster2006precipitable}). We note that the ESO SkyCalc outputs are calibrated against observed values at Paranal, so we do not expect the same behaviour at Hanle. But in the absence of open-source Hanle specific high-resolution transmission calculators, we retain the usage of ESO SkyCalc for this study. The transmission values are linearly interpolated in logarithmic space for intermediate values falling between reference values available for ESO SkyCalc. The time-varying airmass values of the exoplanetary system provided given dates, times and location of observation are computed using \texttt{astroplan}. \texttt{Ratri} provides an easy night lookup tool that queries \texttt{astroplan} to provide a list of suitable nights given the system parameters, and then synthesises the user-demanded night with the PWV quality provided as an input. For all nights in this study, we assume `Good' quality nights which means that the PWVs are sampled between 2.5-3.5\,mm. We note that the mean PWV ranges between 1.5-2.2\,mm at Hanle \citep{anupama202210}, which means that our nights are of slightly worse quality and have deeper telluric lines. Nevertheless, the SVD based detrending procedure we use has been shown to be able to remove telluric contamination quite well \citep{meech2022applications}, so the analysis results should not vary much even if we synthesise better quality nights.

\subsection{HRCCS analysis}\label{sec:hrccs}
We use the open-source pipeline \texttt{Upamana} \footnote{https://github.com/dashspandan/Upamana} \citep{dash2024constraints,dash2025detectability} to detrend and perform HRCCS analysis for each synthetic night of observation, which is in the form of a n$_\mathrm{orders}\times$n$_\mathrm{spectra}\times$n$_\mathrm{pixels}$ data cuboid, where n$_\mathrm{orders}$ is the number of spectral orders (50 for GIANO), n$_\mathrm{spectra}$ is the number of exposures taken during a night, and n$_\mathrm{pixels}$ is the highest number of pixels across a spectral order in the CCD (2048 for GIANO). Based on visual inspection, we saw that spectral orders 0, 1, 13, 14, 24, 25, 26, 27, 28, 29, 38, 39, 40, and 49 either had prominent telluric saturation or had very low flux in general, so these were excluded from all further analysis, leaving 36 spectral orders for the actual HRCCS analysis done in this study.
\\
\\
The pre-processing of the data cuboid is performed by first masking out NaN and low-flux values below 5\% of the median of the highest 300 values in each spectral order as in \citet{dash2025detectability} to 0, then standardising the total data cuboid by subtracting the mean of unmasked values across time for each wavelength value (i.e. for each column in a n$_\mathrm{spectra}\times$n$_\mathrm{pixels}$ array) and then dividing by the standard deviation of the same values before mean subtraction. These pre-processed cuboids are then detrended by using a reduced time-domain SVD algorithm application to calculate the left and right singular vectors and corresponding singular values ranked from highest to lowest. We remove the first $k$ highest ranked singular vectors to remove the contributions of flux variations through the time variation of stellar flux and telluric absorption through the Earth's atmosphere. Both of these contributions are quasi-stationary and within an observation shift by less than one velocity resolution of the instrument, and are hence efficiently removed during such detrending. The choice of $k$ varies from exoplanet to exoplanet and night to night, and is hence calculated through visual confirmation by checking at what value no major telluric contamination is observed in a CCF plot at 0\,km\,s$^{-1}$ (corresponding to detection of H$_2$O in the Earth's atmosphere in the rest-frame of the instrument, which is what we need to remove). We find that a $k=4$ is enough to remove the most dominant telluric residuals, and hence use $k=4$ for WASP-76\,b and use $k=5$ for WASP-77\,A\,b and HAT-P-11\,b because their signals are expected to be weaker compared to WASP-76\,b. This step is followed by multi-linear regression (MLR) to remove the effect of standardisation by scaling of the obtained singular vectors to calculate a noiseless data cuboid with flux contributions of the detrended components. The detrended and residual data cuboid with normalised flux variations around 1.0 is then obtained by dividing the actual flux cuboid by the reconstructed best-fitting cuboid from MLR. We also apply a strong-residual flux correction to this residual data cuboid by using an iterative sigma-clipping algorithm to mask values falling $>$3$\sigma$ away from the median residual and normalised flux value across exposures to 1.0 (i.e. masking performed for each column in a n$_\mathrm{spectra}\times$n$_\mathrm{pixels}$ array). Similar to \citet{dash2024constraints}, we also performed a median division for each spectrum, with the median calculated using only the unmasked values. This serves as a filter and removes any stray planetary continuum induced flux variations in the normalised flux residuals for each exposure.
\\
\begin{deluxetable*}{lccc}
\tablecaption{Priors, injected values and retrieved values for the free-chemistry retrievals of the three simulated targets. Abundances are log mass mixing ratios, as used by \texttt{petitRADTRANS}. The injected abundance profiles vary with altitude, so no single injected value is quoted for them. \label{tab:retrievals}}
\tablehead{\colhead{Parameter} & \colhead{Prior} & \colhead{Injected} & \colhead{Retrieved}}
\startdata
\cutinhead{WASP-76 b}
$T_{\mathrm{int}}$ (K)            & $\mathcal{U}(50,300)$     & \nodata  & $176^{+81}_{-84}$\tablenotemark{a} \\
$T_{\mathrm{eq}}$ (K)             & $\mathcal{U}(1000,4000)$  & $2160$\tablenotemark{c} & $2358^{+148}_{-168}$ \\
$\log \gamma$                     & $\mathcal{U}(-2,4)$       & \nodata  & $2.024^{+1.064}_{-1.137}$ \\
$\log \kappa_{\mathrm{IR}}$       & $\mathcal{U}(-4,1)$       & \nodata  & $-1.282^{+0.638}_{-0.648}$ \\
$v_{\mathrm{sys}}$ (km\,s$^{-1}$) & $\mathcal{U}(-10,10)$     & $-1.110$ & $-1.532^{+0.186}_{-0.188}$ \\
$K_{\mathrm{P}}$ (km\,s$^{-1}$)   & $\mathcal{U}(150,250)$    & $198.56$ & $200.25^{+1.29}_{-1.32}$ \\
$\log(S)$                         & $\mathcal{U}(-1,1)$       & $0$      & $-0.005^{+0.026}_{-0.026}$ \\
$\log X_{\mathrm{H_2O}}$          & $\mathcal{U}(-10,-0.5)$   & \nodata  & $-3.680^{+0.171}_{-0.152}$ \\
$\log X_{\mathrm{CO}}$            & $\mathcal{U}(-10,-0.5)$   & \nodata  & $-2.463^{+0.216}_{-0.199}$ \\
$\log X_{\mathrm{OH}}$            & $\mathcal{U}(-10,-0.5)$   & \nodata  & $-6.053^{+0.520}_{-2.010}$\tablenotemark{b} \\
\cutinhead{WASP-77\,A b}
$T_{\mathrm{int}}$ (K)            & $\mathcal{U}(50,300)$     & \nodata  & $173^{+80}_{-80}$\tablenotemark{a} \\
$T_{\mathrm{eq}}$ (K)             & $\mathcal{U}(500,3000)$   & $1715$\tablenotemark{c} & $2206^{+360}_{-362}$ \\
$\log \gamma$                     & $\mathcal{U}(-2,1)$       & \nodata  & $-0.646^{+0.954}_{-0.847}$\tablenotemark{a} \\
$\log \kappa_{\mathrm{IR}}$       & $\mathcal{U}(-4,1)$       & \nodata  & $-1.460^{+1.544}_{-1.591}$\tablenotemark{a} \\
$v_{\mathrm{sys}}$ (km\,s$^{-1}$) & $\mathcal{U}(-10,10)$     & $1.685$  & $1.297^{+0.432}_{-0.400}$ \\
$K_{\mathrm{P}}$ (km\,s$^{-1}$)   & $\mathcal{U}(150,250)$    & $186.75$ & $189.59^{+3.98}_{-4.51}$ \\
$\log(S)$                         & $\mathcal{U}(-0.5,1)$     & $0$      & $-0.185^{+0.095}_{-0.085}$ \\
$\log X_{\mathrm{H_2O}}$          & $\mathcal{U}(-10,-0.5)$   & \nodata  & $-3.340^{+1.204}_{-0.636}$ \\
$\log X_{\mathrm{CO}}$            & $\mathcal{U}(-10,-0.5)$   & \nodata  & $-3.652^{+1.333}_{-2.757}$ \tablenotemark{b}\\
\cutinhead{HAT-P-11 b}
$T_{\mathrm{int}}$ (K)            & $\mathcal{U}(50,300)$     & \nodata  & $174^{+81}_{-82}$\tablenotemark{a} \\
$T_{\mathrm{eq}}$ (K)             & $\mathcal{U}(400,1800)$   & $850$\tablenotemark{c}  & $1251^{+233}_{-184}$ \\
$\log \gamma$                     & $\mathcal{U}(-2,0)$       & \nodata  & $-1.023^{+0.661}_{-0.628}$\tablenotemark{a} \\
$\log \kappa_{\mathrm{IR}}$       & $\mathcal{U}(-4,0)$       & \nodata  & $-2.078^{+1.173}_{-1.196}$\tablenotemark{a} \\
$v_{\mathrm{sys}}$ (km\,s$^{-1}$) & $\mathcal{U}(-93,-33)$    & $-63.240$ & $-63.368^{+2.953}_{-3.099}$ \\
$K_{\mathrm{P}}$ (km\,s$^{-1}$)   & $\mathcal{U}(50,190)$     & $122.53$ & $119.70^{+12.27}_{-11.97}$ \\
$\log(S)$                         & $\mathcal{U}(-1,1)$       & $0$      & $-0.186^{+0.076}_{-0.073}$ \\
$\log X_{\mathrm{NH_3}}$          & $\mathcal{U}(-10,-0.5)$   & \nodata  & $-3.001^{+0.947}_{-0.945}$ \\
$\log X_{\mathrm{CH_4}}$          & $\mathcal{U}(-10,-0.5)$   & \nodata  & $-2.174^{+0.946}_{-0.990}$ \\
$\log X_{\mathrm{H_2O}}$          & $\mathcal{U}(-10,-1.5)$   & \nodata  & $-7.093^{+2.057}_{-1.877}$\tablenotemark{b} \\
$\log X_{\mathrm{H_2S}}$          & $\mathcal{U}(-10,-1.5)$   & \nodata  & $-6.769^{+2.166}_{-2.087}$\tablenotemark{b} \\
\enddata
\tablenotetext{a}{Posterior is flat over the prior, so the parameter is unconstrained by the data.}
\tablenotetext{b}{Posterior is either pushed against the low-abundance end of the prior or has a long tail,  and is an upper limit.}
\tablenotetext{c}{$T_\mathrm{eq}$ used to generate the injected spectrum in \citet{dubey2024comparative} and \citet{dubey2025quantified}. $T_{\mathrm{eq}}$ for Guillot parametrisation is an irradiation temperature that depends on the assumed heat redistribution. The two are related but not identical, and the comparison is only indicative.}
\end{deluxetable*}
\\
\citet{brogi2019retrieving}, \citet{dash2024constraints} and \citet{cheverall2024feasibility} have all shown that usage of a time-domain SVD based detrending algorithm to detrend datasets also impacts the exoplanetary signal embedded in the dataset by attenuating the line core strength and distorting the line wing shapes to produce artifacts across exposures. Hence, we use the same methodology as outlined in \citet{dash2024constraints} to reprocess the template spectrum before cross-correlation. The reprocessed model is obtained by first injecting the template signal into the noiseless data cuboid computed from MLR in the previous paragraph by Doppler-shifting across exposures to a particular exoplanetary orbital solution characterised by the parameters $v_\mathrm{sys}$ (the systemic velocity of the exoplanetary system) and $K_\mathrm{P}$ (the exoplanet semi-amplitude velocity). The detrending is performed by applying the effect of removing the same singular vectors through a matrix multiplication (see $\beta$ in \citet{dash2024constraints}) and then applying all the masks as calculated for the actual dataset. This reprocessed template is cross-correlated with the residual matrix obtained in the previous paragraph for a grid of $v_\mathrm{sys}$-$K_\mathrm{P}$ to calculate the likelihood at each point in the grid. Detection of an embedded exoplanet signal at the injected orbital parameters (corresponding to a peak in likelihood calculation by summation of likelihoods across exposures along the correct exoplanetary orbital trail) is said to be accomplished when the $v_\mathrm{sys}$-$K_\mathrm{P}$ pair corresponding to the injected exoplanet model can be well constrained and stand out unambiguously compared to every other likelihood value within the total grid of $v_\mathrm{sys}$-$K_\mathrm{P}$ pairs. 
\\
\begin{figure}
    \centering
    \includegraphics[width=\linewidth]{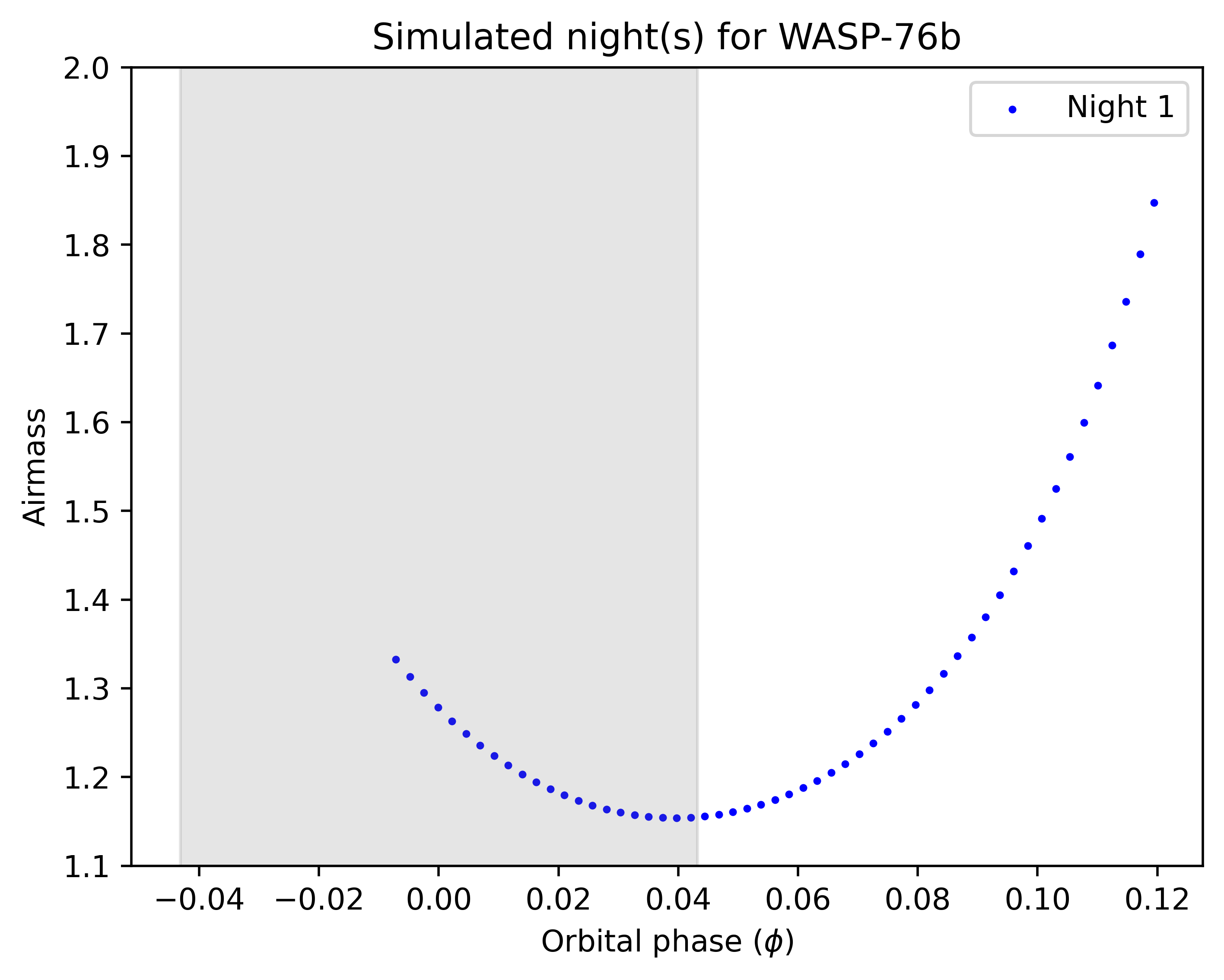}
    \includegraphics[width=\linewidth]{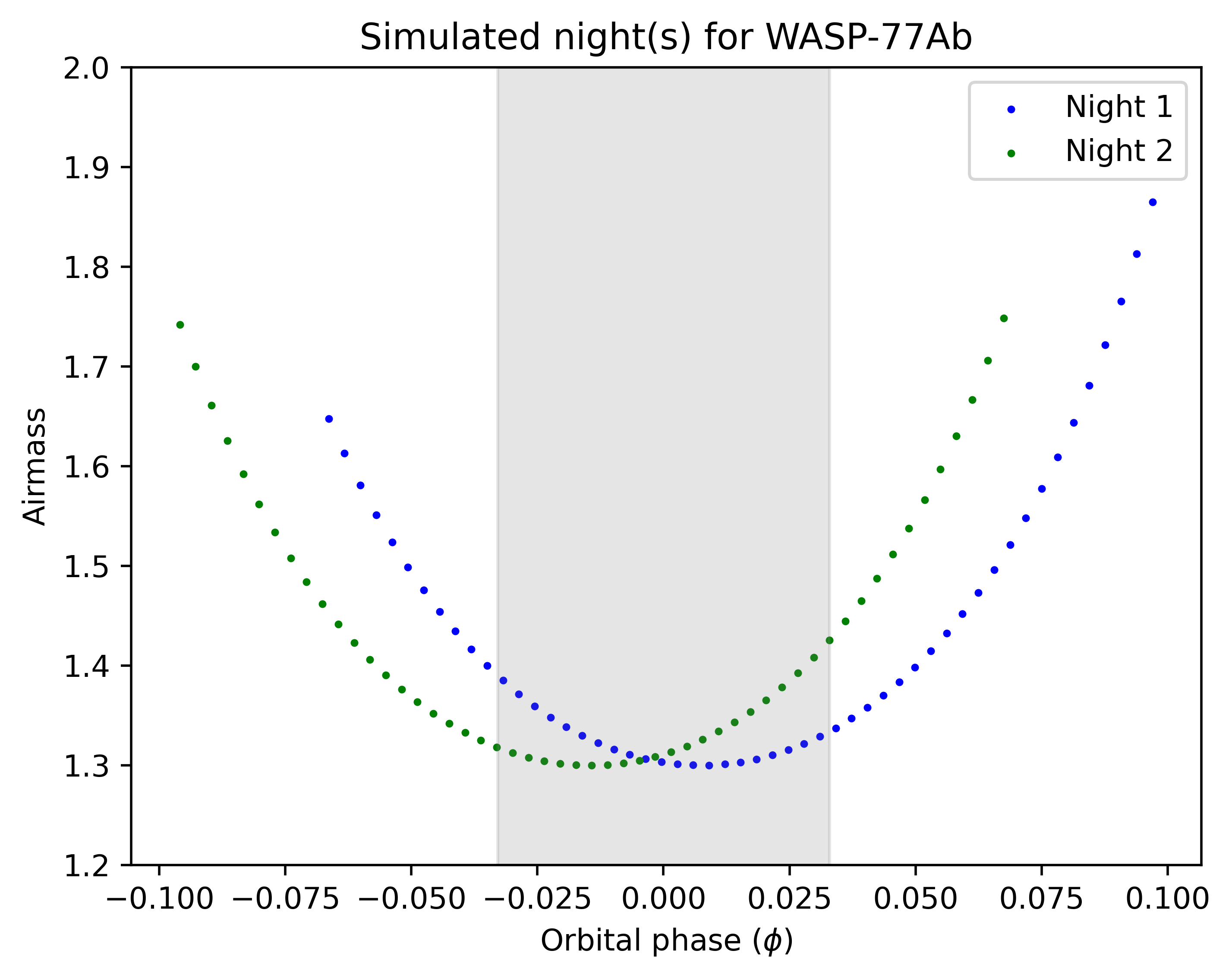}
    \includegraphics[width=\linewidth]{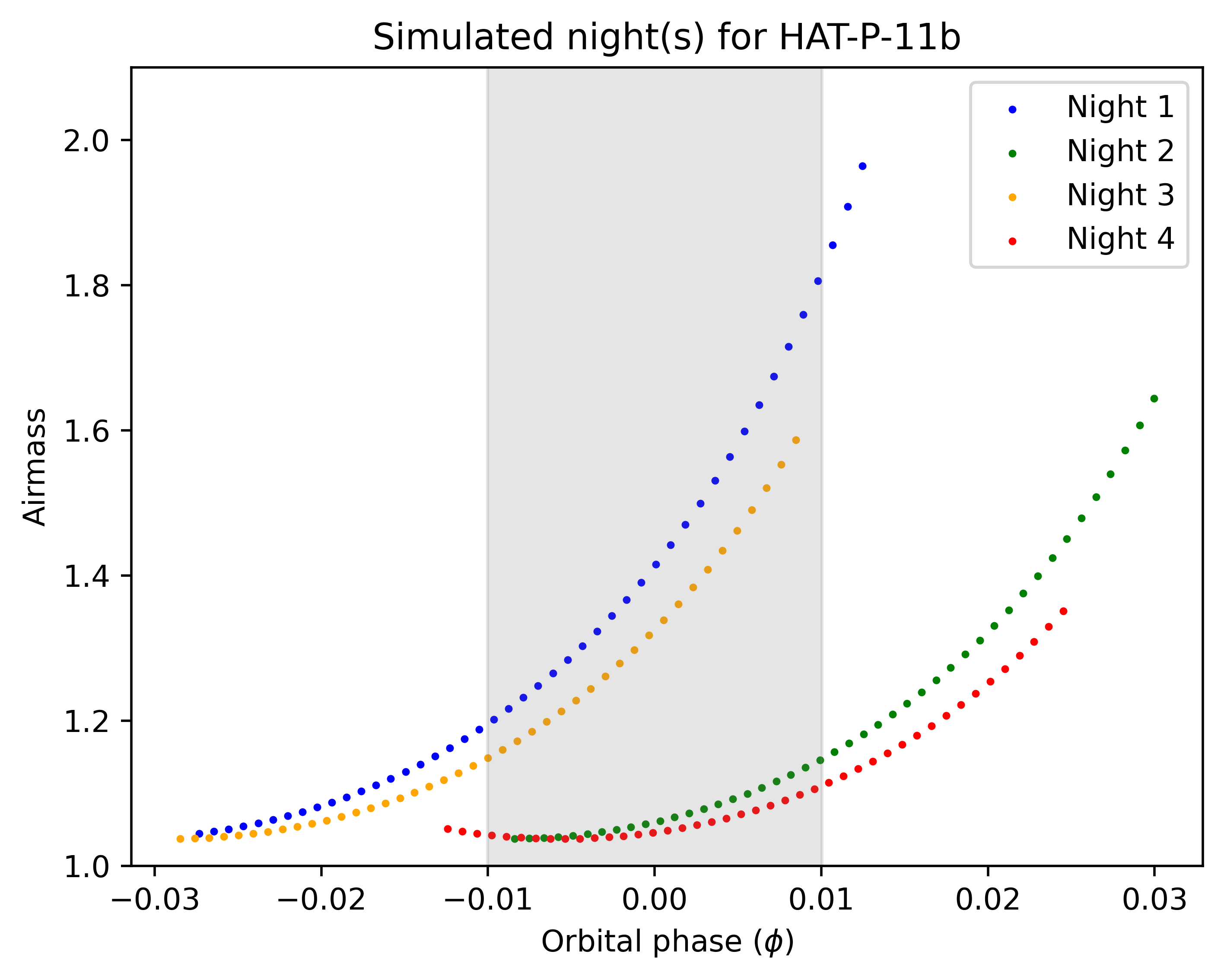}
    \caption{The variation of airmass in the synthetic nights considered in this study:(Top) one night for WASP-76\,b covering a partial transit with exposures taken after egress, (Middle) two nights of full transits for WASP-77\,A\,b with out-of-transit exposures before and after ingress and egress respectively, and (Bottom) four nights for HAT-P-11\,b with two of them covering full transits with exposures taken before and after ingress and two nights covering partial transits with exposures taken either before ingress or after egress.}
    \label{fig:airmass}
\end{figure}
\\
For the likelihood ($L$) calculation, we use the CCF-to-likelihood formula from \citet{brogi2019retrieving,gandhi2019hydra}:
\begin{equation}
        \log(L) = -\frac{N}{2}\log[s_{f}^{2} - 2SR(s) + S^{2}s_{g}^{2}], \label{logleq}
\end{equation}
where $s_{f}^{2}$ (data variance), $s_{g}^{2}$ (model variance) and $R(s)$ (cross-covariance) are calculated as
\begin{eqnarray}
s_{f}^{2} & = & \frac{1}{N}\sum_{n}f^{2}(n), \nonumber \\
s_{g}^{2} & = & \frac{1}{N}\sum_{n}g^{2}(n), \nonumber \\
R(s)      & = & \frac{1}{N}\sum_{n}f(n)g(n-s). \label{likelihoodterms}
\end{eqnarray}
$f(n)$ and $g(n)$ are found by subtracting the mean from all values in each row in each order of the detrended residual matrix, and the corresponding row from each order from the reprocessed residual matrix respectively. $s$ is a wavelength shift, calculated from the Doppler-shift of the template model for each tested value of exoplanet orbital velocity i.e. it depends on each point of the $v_\mathrm{sys}$-$K_\mathrm{P}$ grid. The scale factor $S$ is a factor by which the model template is multiplied to find the highest likelihood with the data through cross-correlation. When the model can correctly represent the data and the reprocessing step is adequate to very well reproduce the effect of detrending on the template model, $S \sim$ 1. Similar to \citet{dash2025detectability}, we set $S=1$ as from our test 3-parameter retrievals we find $\log(S)$ to be close to 0 for all the exoplanets studied here (an example 3-parameter retrieval for WASP-76\,b showcasing this is shown in Figure \ref{fig:3compocornerplotwasp76b}). 
\\
\\
For the exoplanets we consider in this study, the systemic velocities of the exoplanetary systems are known from literature. Hence, we subtract out this systemic value from all $v_\mathrm{sys}$ values in the grid resulting in a $v_\mathrm{rest}$-$K_\mathrm{P}$ grid, where $v_\mathrm{rest}$ is the rest-frame velocity of the exoplanetary system. The grid-range and grid-spacings for each exoplanet are all described in Section \ref{results}. We first calculate a $\log(L)$ value for each $v_\mathrm{rest}$-$K_\mathrm{P}$ pair in the grid by using each row for each order in the detrended residual matrix and the corresponding row in the same order in reprocessed residual matrix, followed by summing across all rows in the order, and summing across orders to calculate a single $\log(L)$ value. As pointed out before, the highest $\log(L)$ value within the $v_\mathrm{rest}$-$K_\mathrm{P}$ grid in case of a detection is expected at injected $v_\mathrm{rest}$-$K_\mathrm{P}$. As in \citet{dash2024constraints}, we calculate the confidence interval maps for rejection of orbital parameter grid points compared to the constrained value with the highest likelihood via a likelihood ratio test followed by application of Wilks' theorem \citep{wilks1938large} for 2 degrees of freedom ($v_\mathrm{rest}$ and $K_\mathrm{P}$). A strongly constrained signal in the grid space (termed a `detection' for the purposes of this study) appears as a series of tight, narrow and concentric contours around a certain $v_\mathrm{rest}$ and $K_\mathrm{P}$ pair and the rest of the grid space is disfavoured at more than 4-5$\sigma$. We again wish to note that it is the correct exoplanetary orbital solution which is being isolated in this high-resolution spectroscopic analysis rather than the presence of any molecule directly, unlike the analysis most commonly used for low-resolution space based data. So, the confidence interval maps do not represent detection significance of molecules compared to a flat line, but whether the Doppler shifted model template constructed from having a set of molecules or a single molecule in isolation produces a peak in likelihoods at the expected exoplanetary radial velocity at each exposure compared to other tested exoplanetary radial velocities. 
\\
\\
The open-source version of \texttt{Upamana} provides two options to perform a free-retrieval analysis - defined as a retrieval where the P-T profile is analytic and the chemical abundances are defined as a single constant value throughout the atmosphere - as well as a Jupyter notebook to perform a 3-parameter retrieval where the template spectrum is held constant (same as the input spectrum that is injected into the simulated nights) and the $v_\mathrm{sys}$, $K_\mathrm{P}$ and $\log(S)$ are retrieved. The latter notebook was used to confirm that injected signatures could indeed be retrieved close to their injected values and for $\log(S) \sim 0$ for all exoplanet cases used here. For the free-retrievals, we use MultiNest \citep{feroz2009MultiNest} via the PyMultiNest python module \citep{buchner2016pymultinest} to perform the nested sampling with 1000 live points and an evidence tolerance of 0.1. The forward modelling for each call of the sampling subroutine to generate a spectral template to cross-correlate against detrended data is performed using the latest version of \texttt{petitRADTRANS}. Since \texttt{petitRADTRANS} works using mass-mixing ratios (MMRs) internally, we show the retrieved MMR for each chemical species in our retrievals (see Table \ref{tab:retrievals}), rather than the more commonly used volumetric mixing ratio (VMR). While running the retrievals, we do not include the effect of a cloud deck (i.e. $P_\mathrm{cloud}$ set as False) or the broadening parameter provided to account for additional broadening of the exoplanet spectrum rather than just instrumental broadening ($v_\mathrm{broad}$ set as False). Thus, for free-retrievals, we only consider the two dynamical parameters as in the Jupyter notebook (plus $\log(S)$), the four-parameters characterising a Guillot analytic P-T profile ($T_\mathrm{int}$, $T_\mathrm{eq}$, $\log{\gamma}$ and $\log{\kappa}$) \citep[see][for details about each parameter]{guillot2010radiative}, and the provided chemical species for each exoplanet case as free-parameters. 

\section{Results} \label{results}
\subsection{Best targets for HRCCS detectability} \label{demographics}
The demographic analysis on best-case visibility and detectability performed by \texttt{nlotsim} across the entire parameter space for confirmed exoplanets shows that there is a large  and diverse sample of exoplanets across all classes that can be observed and potentially characterised using the proposed high-resolution spectrograph at the NLOT. Figure \ref{fig:eventplots} shows that the shortest period exoplanets among the visible targets, a population comprising the ultra-short period super-Earths and ultra-hot and hot Jovians, offer the largest number of opportunities to be observed from both emission and transmission from the location of NLOT at Hanle. However, as seen in Figure \ref{fig:scaleplots}, only hot and ultra-hot Jovians and sub-Jovians present the best signal contrasts both in transmission and in emission due to their large scale heights and high equilibrium temperatures. Some ultra-hot super-Earths also have high equilibrium temperatures, which increases their detectability in emission compared to transmission. 
\\
\\
However, the contrast itself does not determine the detectability as the actual signal manifests as the contrast times the total signal we receive from the stellar host. In Figure \ref{fig:snrstarplot}, we see that by setting some consistent thresholds for observing all stellar hosts in transmission and emission, the SNR$_{\star}$ in the \emph{K}-band is again highest for a population of ultra-hot and hot Jovians and sub-Neptunes, which can all get to SNR$_{\star} > 10^3$ within a single observation block. The HRCCS detectability also needs the exoplanet to be moving quickly across the observation block which would increase the chance of its signal not being removed during the SVD/PCA based detrending procedure. Since the orbital velocity depends on the exoplanet's orbital distance from its host star, this velocity sweep selection then privileges exoplanets in short period orbits i.e. mostly the large ultra-hot and hot Jovians. This is especially relevant for the exoplanets seen in emission as we know that exoplanets with sub-resolution element velocity sweeps can still be detected in transmission \citep{cheverall2024feasibility,dash2026probing}.
\\
\\
By combining all the terms calculated above and then accounting for the fact that only some particular number of lines in a given spectral template can be resolved for each exoplanet (here ad hoc assumed to be 1000 for every planet), we can then calculate the best-case SNR$_\mathrm{planet}$ versus the best-case velocity sweep for all exoplanets, as seen in both rows of Figure \ref{fig:snrplots}. The top row is the measurement for the best-case observation block throughout a year, while the bottom row shows the same SNR$_\mathrm{planet}$ scaled by the total number of observing blocks within a year to show the upper limit of HRCCS detectability. To provide a quantitative measure of the demographics of detectable exoplanets across each planetary class, we also provide a census in Table \ref{tab:census}. In the top row of Figure \ref{fig:snrplots}, the best targets for a single observing block in transmission are all mostly ultra-hot, hot and sub-Jovian sized exoplanets (13, 97 and 14 out of the total 131 detectable exoplanets), with only 7 smaller sub-Neptunes making the cut. When year long campaigns are considered, a larger population of sub-Neptunes and water-rich super-Earths and rocky exoplanets also become detectable (117, 3 and 3 respectively out of 519). Ultra-hot and hot Jovians are also the best targets to be observed in emission in both single observation blocks (45 and 222 respectively out of a total population of 268) and year long campaigns (49 and 394 out of a total of 502) as apart from being at detectable contrasts with respect to their stars due to their high equilibrium temperatures, their velocity spreads across a standardised observing block threshold are also large enough due to their close-in nature. Most of the sub-Neptune and super-Earth exoplanet population would thus remain inaccessible to detection and characterisation with emission spectroscopy even with year long observing campaigns (with only 23 and 16 being detectable out of a visible population of thousands). 
\\
\\
The year-specific columns in Table \ref{tab:census} assume that every qualifying event within the year is observed and co-added at the level of the best-case detection scenario, and are therefore strict upper limits as noted in Section \ref{detthresh}. Another way to plan a large scale observing programme is to determine how many events a given exoplanet would actually require i.e. the reverse of what we have found in Section \ref{detthresh}. Since co-addition in the best-case scenario scales the signal-to-noise as $\sqrt{N}$, an exoplanet with a single-event value of $\mathrm{SNR_{planet,single}}$ reaches a SNR$_\mathrm{planet}=5$ detection threshold after $N = (5/\mathrm{SNR_{planet,single}})^2$ events (see Appendix \ref{Nthresh} for details). We compute $N$ for every exoplanet with at least one qualifying window and show the resulting cumulative distributions in Figure \ref{fig:eventstillN}, where we additionally also apply a 72\% usable-night fraction reported for Hanle by \citet{anupama202210} to the number of events available for each exoplanet within a year. In transmission, 276 exoplanets reach the threshold within three transits and 549 within ten, but only 400 of the 549 have that many usable transit windows available to them within a year. The schedulable fraction falls steadily with the length of the campaign, from 97\% for a single transit to 92\% at three, 87\% at five and 73\% at ten, and the corresponding curve flattens off beyond this point. The exoplanets in this growing gap are limited by the fact that the location at Hanle does not offer them that many qualifying events within a year to be detectable. In emission, the two populations remain nearly identical, with 421 exoplanets reaching the threshold within ten events and 415 of them having that many qualifying events available to be detectable within the year. This is because dayside observation windows recur far more frequently compared to transmission windows.
\\
\\
For the three targets, WASP-76\,b, WASP-77\,A\,b and HAT-P-11\,b, that we look at in detail in the following sub-sections, WASP-76\,b is the easiest to observe even across a single observing block in transmission. The other two planets remain close to the SNR$_\mathrm{planet} = 5$ detection threshold, but are more easily detectable when all the events throughout a year are co-added, and thus would probably need more nights for a conclusive detection. For the emission cases, both WASP-76\,b and WASP-77\,A\,b would be easily detectable even with a single observation block, but HAT-P-11\,b should just be barely detectable with a year long observing campaign. Since all three of our chosen exoplanets would be more easily detectable in transmission in the minimum observation time, we now proceed to see if they are still detectable when realistic observing nights and more realistic detrending procedures are considered. This helps us benchmark the kind of demographic analysis performed here.

\subsection{WASP-76\,b}
\subsubsection{Simulated night}
Since WASP-76\,b is an ultra-hot Jupiter, it is the easiest target to characterise in our sample due to its large scale height. Hence, we simulate only one night of observation with a partial transit starting at 2027-12-11 13:10:00 UTC and ending at 2027-12-11 18:40:00 UTC for a total of 5.5 hours capturing the exoplanetary orbital phases from -0.007 to 0.119. We use an exposure time of 300\,s resulting in a total of 55 exposures, of which the first 22 exposures fall within the transit of the exoplanet. The airmass variation as shown in the top panel of Figure \ref{fig:airmass} goes from 1.35$\rightarrow$1.15$\rightarrow$1.9.

\subsubsection{Detectability}
\begin{figure*}
    \centering
    \includegraphics[width=1.1\linewidth]{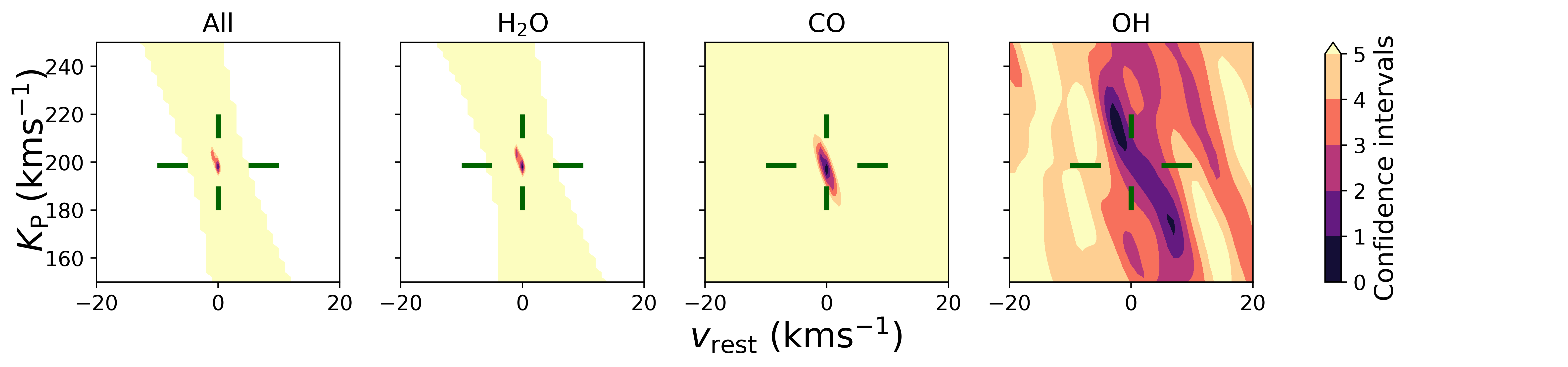}
    \caption{Retrieved $v_\mathrm{rest}-K_\mathrm{P}$ maps from cross-correlation with the injected template spectrum for the case of WASP-76\,b. All represents the cross-correlation directly with the spectrum injected in the synthetic night of observation and showcases very tight contours for both retrieved parameters, while the molecule-wise maps represent cross-correlation with spectral templates constructed by assuming the presence of just that species alone (along-side H$_2$ and He). Both H$_2$O and CO being highly abundant contribute the most to the detectability of this exoplanet, while OH is not detectable (but still has an upper limit for abundance estimation from Figure \ref{fig:wasp76bfreeret}).}
    \label{fig:wasp76bdetect}
\end{figure*}

Figure \ref{fig:wasp76bdetect} shows the $v_\mathrm{rest}$-$K_\mathrm{P}$ confidence interval plot after HRCCS analysis on the single night of observation. The assumed template model showcases a clear detection with very tight constraints on retrieved values of $v_\mathrm{rest}$ and $K_\mathrm{P}$, both of which coincide with the injected values for this exoplanet. Similar to \citet{dash2026probing}, we also constructed spectral templates for each molecule by only retaining that molecule alongside H$_2$ and He and following the procedure in Section \ref{models}. This allows us to check for single molecule detections in our simulated dataset in a way commonly utilised by the community at large to present detections from real data. The cases for H$_2$O and CO both present strong detections at the exact same retrieved parameters as in the complete template model scenario, with H$_2$O showing the stronger detection overall. The case for OH does not present a strong detection, but instead selects for a preferred set of values shifted away from the injected set of values (which are still within the 2-$\sigma$ contours). None of the other species used to construct the total injected model are abundant enough to be detected in the \emph{YJHK} bands with the simulated number of exposures\footnote{found using the 1D optimistic test pipeline provided in \texttt{Ratri}}, so we decided to do a free-chemistry retrieval using only H$_2$O, CO and OH as the free species. 
\\
\\
The free-retrieval corner plot and the retrieved P-T profile are shown in the Figure \ref{fig:wasp76bfreeret}. A retrieval is at the foremost sensitive to the orbital parameters, and hence both $v_\mathrm{sys}$ and $K_\mathrm{P}$ are very well constrained, matching the conclusion from our detection plots. However, while the injected value of $K_\mathrm{P}$ is within the 2-$\sigma$ contours of the retrieved value, the injected value of $v_\mathrm{sys}$ is within the 3-$\sigma$ contours. These shifts in the orbital parameters are also seen in the 3-parameter retrieval in Figure \ref{fig:3compocornerplotwasp76b}. Such shifts have previously been seen with real datasets of ultra-hot Jupiters (see \citet{brogi2023roasting} for the case of WASP-18\,b), but are now also seen here using a simulated dataset. Thus we present a case where shifts for retrieved orbital velocities in literatures could have been potentially induced by pipeline peculiarities. One possible cause is that analysing only one observation makes $v_\mathrm{sys}$ and $K_\mathrm{P}$ anti-correlated. This anti-correlation is evident due to the tilted combined $v_\mathrm{sys}-K_\mathrm{P}$ contours, with the injected orbital solution lying along the anti-correlation diagonal. However, a proper analysis of why such shifts can arise is outside the aims for this study and is left for a future work.
\\
\\
From the same corner plots, both H$_2$O and CO show tight constraints on their retrieved abundances ($\log(\mathrm{MMRs})$ of -3.680 $^{+0.171}_{-0.152}$ and -2.463$^{+0.216}_{-0.199}$ respectively, showcasing the fact that a partial transit using the proposed instrument is not just sensitive to detecting these species, but also allows them to be characterised precisely. We also retrieve a strong upper limit on the OH abundance ($\log(\mathrm{MMR}) = -6.053^{+0.520}_{-2.010}$), even though we did not have a strong detection for this molecule in the detection plot. Since CO and H$_2$O are typically the major species needed to calculate the C/O ratio, we can calculate the C/O ratio to be ($0.913^{+0.021}_{-0.027}$), which has implications for understanding the formation history of these classes of exoplanets. In HRCCS analysis, placing strong constraints on the temperature structure is difficult as the continuum information is removed during the processing step. Thus, this information comes from the line contrast between the retrieved species. For this dataset the constraints on the three included species allows the retrieval to prefer Guillot P-T profiles characterised by a well constrained positive value of log($\gamma$), a well constrained negative value of log($\kappa$) and a high-value of $T_\mathrm{eq}$ (2358$^{+148}_{-168}$\,K), together indicating a preference for P-T profiles inverted in their upper atmosphere, consistent with the thermal inversion expected for an ultra-hot Jupiter.
\\
\\
We can also compare our results against the assumed P-T profile and the abundances of elements used to construct the injected spectral template \citep[see Figures 2 and 5 in][]{dubey2024comparative}. For abundances, we find that the injected abundances for CO and OH are consistent with the 1-$\sigma$ contours of their retrieved abundances. For H$_2$O, the retrieved abundance value is depleted compared to the injected value by $>2\sigma$. Our retrievals are most sensitive to the region between 0.06 and 0.003 bar where the retrieved temperatures can vary between 1900\,K and 2300\,K (including the 1-$\sigma$ contours) versus the 1500-2300\,K variation in the original P-T profile used, which shows a hotter retrieved atmospheric profile in the deeper layers. The $T_\mathrm{eq}$ used in \citet{dubey2024comparative} was 2160\,K which falls within the 2-$\sigma$ contours of our retrieved result. The C/O ratio used in the same study was 0.825\footnote{This value is directly obtained from the chemistry profiles, which is different from the 1.2 noted in the source paper itself}, which is lower than our retrieved value. Because of our assumption of vertically constant abundance profiles for free-retrievals, we find an atmosphere which is hotter than expected in the region probed by our retrievals. Our corner plots show correlations between $\log(S)$, the abundance of H$_2$O and $T_\mathrm{eq}$. Thus the overestimation of the atmospheric temperature, while having the retrieved $\log(S)$ being close to 0, causes a depletion of oxygen abundance to scale down the line depths, and pushes up the retrieved C/O value. Nevertheless, even with this free-retrieval approach, our retrieved values are in general quite close to the injected values. We speculate that a grid-based equilibrium retrieval analysis akin to the one in \citet{brogi2023roasting} might help resolve the discrepancy between injected and retrieved parameters by removing the assumption of constancy of the chemical abundance profiles. Likewise, the Guillot P-T profile assumption itself might also be too simplistic to fully characterise the complex PT of the injected signal. However, an analysis by including all these complexities is currently out of scope of this study since we are more interested in whether the proposed instrument would allow detections of species in the atmospheres of exoplanets, and not whether the retrieval assumptions commonly made in literature can result in accurate retrievals. However, this kind of injection-retrieval analysis to test some of the most common retrieval assumptions will be performed in the future.

\subsection{WASP-77A\,b}
\subsubsection{Simulated nights}
For this exoplanet, we simulate two nights of observations, each covering the total transit with some amount of out-of-transit exposures also recorded before and after ingress and egress respectively. Night 1 starts at 2028-12-15 13:10:00 UTC and ends at 2028-12-15 18:30:00 UTC covering 5.33 hours and orbital phases between -0.0688 to +0.0946. As shown in the middle panel in Figure \ref{fig:airmass}, the airmass ranges from about 1.65$\rightarrow$1.3$\rightarrow$1.9. Night 2 also covers 5.33 hours, starting at 2029-12-09 13:20:00 UTC and ending at 2029-12-09 18:40:00 UTC, and covers orbital phases between -0.0987 and +0.0647. The airmass variation is from 1.75$\rightarrow$1.3$\rightarrow$1.75. We use an exposure time of 300\,s, resulting in 53 exposures for Night 1 with 21 of them capturing the transit, and 53 exposures in Night 2 with 20 of them capturing the transit.

\subsubsection{Detectability}\label{sec:w77detect}
\begin{figure*}
    \centering
    \includegraphics[width=1.05\linewidth]{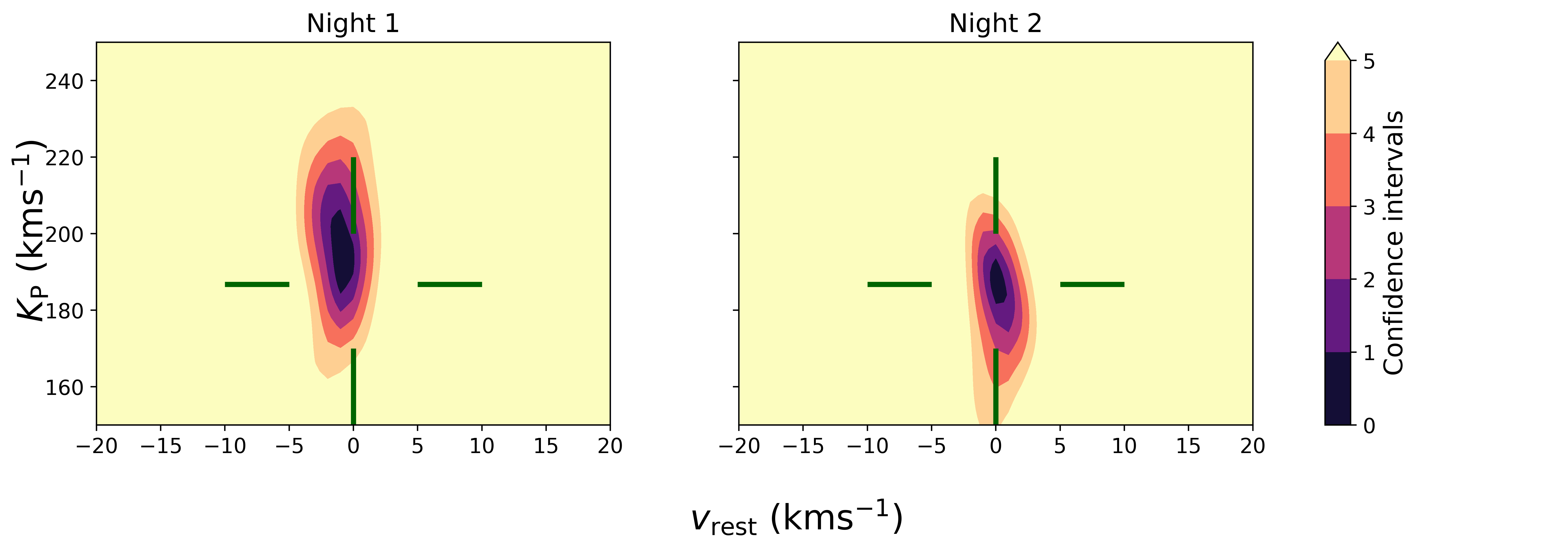}
    \includegraphics[width=1.05\linewidth]{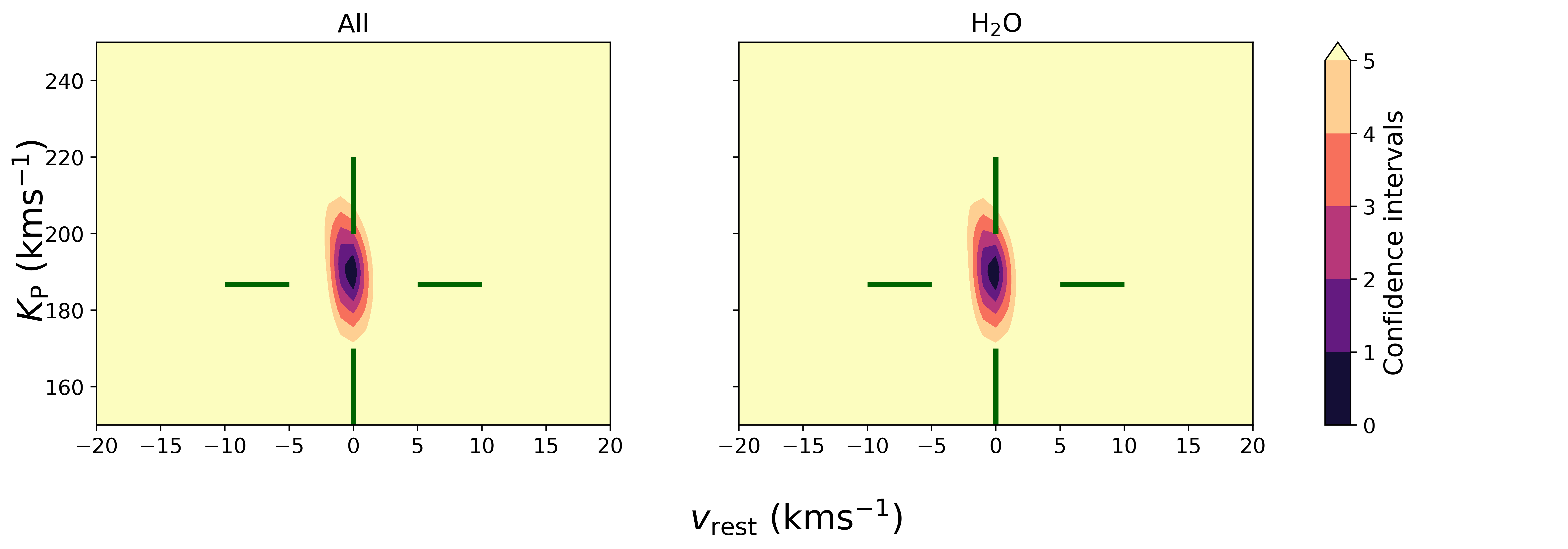}
    \caption{Retrieved $v_\mathrm{rest}-K_\mathrm{P}$ maps from cross-correlation with the injected template spectrum for the case of WASP-77A\,b. All represents the cross-correlation directly with the spectrum injected in the two synthetic nights of observation. While the injected signal is detectable for both synthetic nights (top row), the shape of the contours differs for each night. Combining both nights provides a much tighter detection (bottom row left panel). The combined H$_2$O detection (bottom row right panel) is also tight and very similar to the combined total detection, showcasing that almost all the signal is coming from cross-correlation with H$_2$O lines.}
    \label{fig:wasp77abdetect}
\end{figure*}

The $v_\mathrm{rest}$-$K_\mathrm{P}$ confidence interval plot for each night using the complete model template is shown in the top row of Figure \ref{fig:wasp77abdetect}. The template can be well detected close to the injected $v_\mathrm{rest}$ and $K_\mathrm{P}$ values for each night, but the level of detection and shift in the orbital parameters varies with Night 2 providing tighter detection constraints overall. Since the properties of the simulated data and noise structure for each night vary due to differing initial noise seeds, these variations are an expected outcome and we expect similar variations from night to night in real datasets as well. Having two nights of data thus allows us to combine these datasets to attempt a tighter detection within the orbital velocity grid. Indeed, after combining we get a much tighter detection with the retrieved orbital parameters coinciding with the injected orbital parameters, as shown in the first panel of the bottom row in Figure \ref{fig:wasp77abdetect}. The spectrum of this exoplanet is dominated by H$_2$O due to its high opacity, even though H$_2$O is slightly less abundant compared to CO (see chemical profiles in Figure \ref{fig:wasp77abfreeret}), so we expect only H$_2$O to be detectable using the optimistic pipeline in \texttt{Ratri}, and it is indeed very easily detectable using these two nights in the right panel of the bottom row in Figure \ref{fig:wasp77abdetect}. 
\\
\\
The free-retrieval corner plot for this exoplanet is shown in Figure \ref{fig:wasp77abfreeret}. Unlike the case of WASP-76\,b, the injected orbital parameters of this exoplanet are within the 1-$\sigma$ contours of the retrieved values, as expected from the detection plot. The abundance of H$_2$O is well constrained ($\log(\mathrm{MMR}) = -3.340^{+1.204}_{-0.636}$), with the lower limit being better established compared to its upper limit. The injected value of H$_2$O lies within the 1-$\sigma$ contours of its retrieved value. CO presents only an upper limit ($\log(\mathrm{MMR}) = -3.652^{+1.333}_{-2.757}$), with the injected value lying along the retrieved upper 1-$\sigma$ contour, which means that we cannot estimate the C/O ratio precisely from just these two nights alone. Comparing the value of the retrieved P-T profile parameters with the P-T profile from \citet{dubey2024comparative} shows discrepancies, with the retrieved profile for the retrieval-sensitive region (0.001 to 0.067 bar) being hotter compared to the injected profile, especially in the upper layers. The $T_\mathrm{eq}$ thus retrieved is much higher compared to the one used to simulate the template spectrum (2206$^{+360}_{-362}$\,K vs. 1715\,K which is still within the 2-$\sigma$ contours). This higher retrieved value of $T_\mathrm{eq}$ is compensated by the slightly lower retrieved value of $\log(S)$ of -0.185. Thus, while the correlations among the multiple line-depth scaling terms might cause slight discrepancies between the injected and retrieved values, most of the retrieved values are still overall compatible with their injected counterparts.

\subsection{HAT-P-11\,b}
\subsubsection{Simulated nights}
As a warm Neptune-sized sub-Jovian, HAT-P-11\,b is the most difficult object to characterise within our sample, and even in efforts with real datasets, this is one of the very few sub-Jovian exoplanets so far to have shown any definitive molecular detections using HRCCS \citep{basilicata2024gaps}. Thus we simulate four nights of observations to get enough signal to properly constrain our detection and subsequently attempt a characterisation from a free-retrieval. Night 1 starts at 2027-10-14 13:40:00 UTC and ends at 2027-10-14 18:20:00 UTC with the airmass going from about 1 to 2 as seen in the bottom panel of Figure \ref{fig:airmass}, and covering 4.67 hours and orbital phases from -0.0276 to +0.0122. Night 2 covers 4.5 hours between 2028-09-30 14:00:00 UTC and 2028-09-30 18:30:00 UTC with the airmass going from 1 to 1.6 and the orbital phases from -0.0087 to +0.0296. Similarly, Night 3 is a 4.33 hours observation between 2028-09-25 14:20:00 UTC and 2028-09-25 18:40:00 UTC with the airmass going from 1 to 1.6 and the orbital phases from -0.0288 to +0.0081. Lastly, Night 4 is also a 4.33 hour observation from 2029-09-12 14:20:00 UTC to 2029-09-12 18:40:00 UTC, with the airmass going from 1 to 1.4 and the orbital phases from -0.0128 to +0.0241. We use 300\,s exposures resulting in 46, 45, 43 and 43 exposures for the nights respectively with 23, 22, 22 and 23 exposures out of them covering the transit.

\subsubsection{Detectability}
\begin{figure*}
    \centering
    \includegraphics[width=1.05\linewidth]{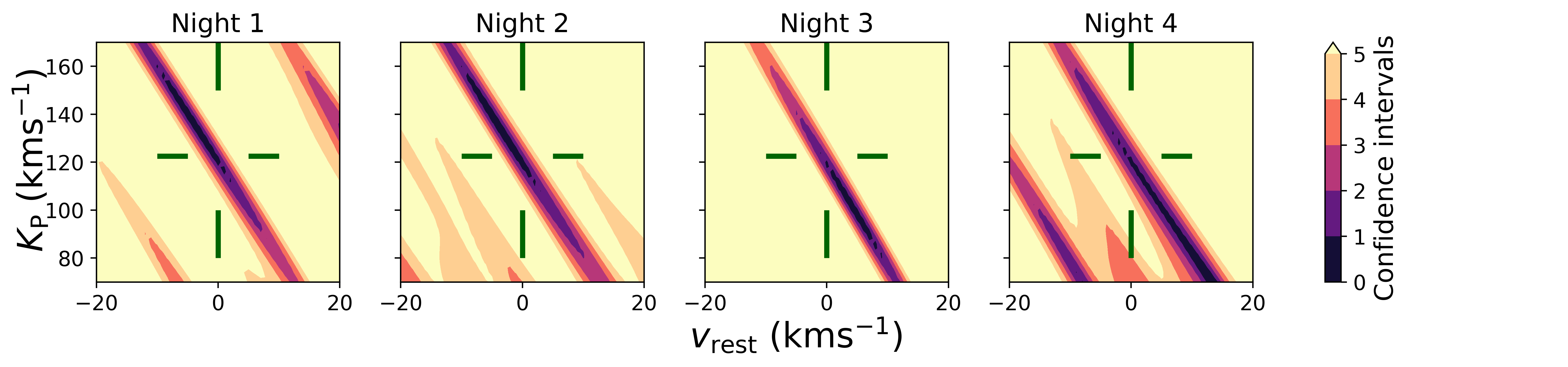}
    \includegraphics[width=1.05\linewidth]{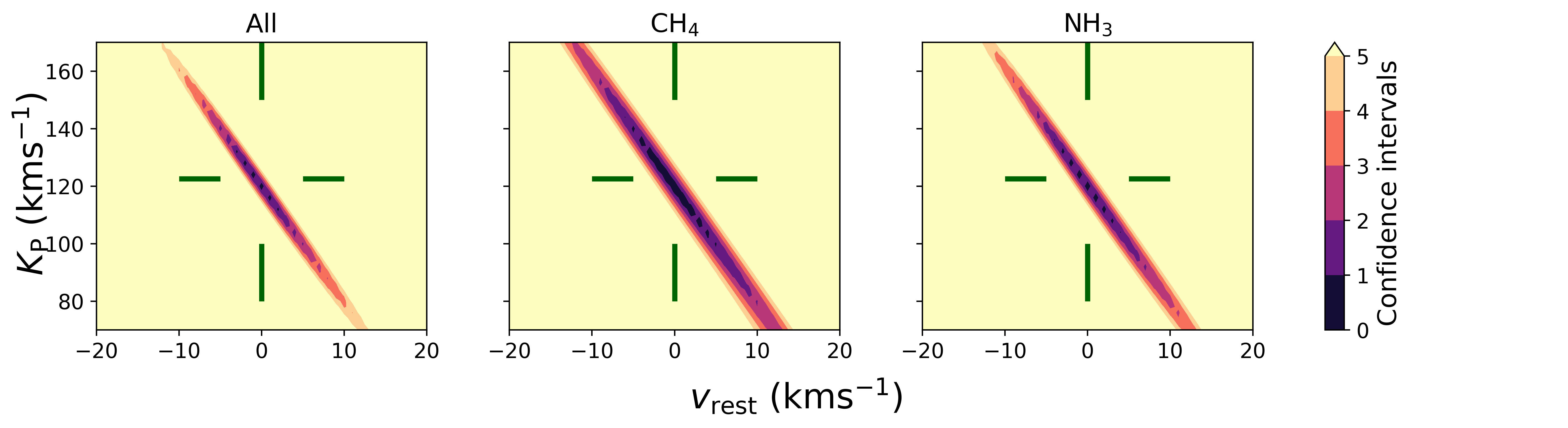}
    \caption{Retrieved $v_\mathrm{rest}-K_\mathrm{P}$ maps from cross-correlation with the injected template spectrum for the case of HAT-P-11\,b. All represents the cross-correlation directly with the spectrum injected in the four synthetic nights of observation. While the injected signal is only marginally constrained for all synthetic nights (top row), the shape of the contours varies per night. Combining all four nights provides a much tighter constraint on the retrieved parameters (bottom row left-most panel). The combined CH$_4$ and NH$_3$ maps (bottom row middle and right-most panels) also showcase detections for each molecular template separately, but each with much looser contours compared to the case with all molecules included.}
    \label{fig:hatp11babdetect}
\end{figure*}

The $v_\mathrm{rest}$-$K_\mathrm{P}$ confidence interval plot for each night using the complete model template is shown in the top row of Figure \ref{fig:hatp11babdetect}. All four nights show weak detections with many spurious structures being produced away from the expected signal, with the expected exoplanetary $v_\mathrm{rest}-K_\mathrm{P}$ lying within the 1-2$\sigma$ contours, but the contours on both K$_\mathrm{P}$ and $v_\mathrm{rest}$ being large. Similar large contours due to an anti-correlation between $v_\mathrm{sys}$ and $K_\mathrm{P}$, caused due to the exoplanet's comparatively long orbital period (and thus a small velocity change during its transit), was also seen in \citet{basilicata2024gaps}. Adding in the likelihoods of all four nights provides a strong detection with much tighter constraints on the retrieved orbital parameters, as shown in the left-most plot of the bottom panel in Figure \ref{fig:hatp11babdetect}. The same plot shows a discontinuity between the 1-$\sigma$ contours, which is an imaging artifact caused due to our usage of a coarse sampling of the $v_\mathrm{rest}-K_\mathrm{P}$ parameter space to calculate the likelihood values over the entire grid. The adding of all four nights also results in both CH$_4$ and NH$_3$ being detected, the only two molecules we expect to be detectable using the optimistic pipeline in \texttt{Ratri}, although with much looser constraints on the orbital parameters compared to the case with all molecules present. Nevertheless, the injected orbital values always fall within the 1-$\sigma$ contours.
\\
\\
We performed a free-retrieval for this exoplanet similar to our previous exoplanets and the results are shown in Figure \ref{fig:hatp11bbfreeret}. For the orbital parameters, the injected values are well within the 1-$\sigma$ contours of the retrieved values, as also expected from the detection plots. For the molecules included in our free-retrieval, NH$_3$ and CH$_4$ being the molecules actually detected present broad but well constrained abundance values ($\log(\mathrm{MMR})$ of $-3.001^{+0.947}_{-0.945}$ and $-2.174^{+0.946}_{-0.990}$ respectively) with the retrieved values exceeding the injected values by more than 1$\sigma$. However, NH$_3$ and CH$_4$ abundances are strongly correlated with each other in the retrieval, with the injected values lying on the 1$\sigma$ contour of the correlation diagonal. Since neither H$_2$O nor H$_2$S can be actually detected, they show expected upper limits for their abundances ($\log(\mathrm{MMR})$ of $-7.093^{+2.057}_{-1.877}$ and $-6.769^{+2.166}_{-2.087}$ respectively) with the injected values being nevertheless within the 1$\sigma$ contours. The retrieved $T_\mathrm{eq}$, and in general the retrieved P-T profile, is much hotter compared to the injected equilibrium temperature ($\sim850\,K$) and P-T profile for this exoplanet. The lower than expected value of $\log(S)$ might be a result of an offset for deeper line depths produced by more abundant CH$_4$ and NH$_3$ and a hotter atmosphere. So, for this scenario, our free-retrieval approach prefers a hotter atmosphere for our warm-Neptune but is still able to constrain the abundances of detectable molecules quite close to their injected values.

\section{Discussion}\label{discussion}
\subsection{Comparing optimistic with realistic results} \label{sec:optvsreal}
\begin{deluxetable*}{lccccccc}
\tablecaption{Optimistic predictions from \texttt{nlotsim} compared with the realistic detections obtained from the end-to-end simulations. SNR$_{\rm planet}$ is the value for the best single transmission block from the top-left panel of Figure~\ref{fig:snrplots}, and $N_{\rm req} = \lceil (5/{\rm SNR}_{\rm planet})^2 \rceil$ is the number of co-added transits required to reach the detection threshold from Equation~\ref{eq:nevents}. $\Delta\chi^2$ is measured against the $S = 0$ model following Equation~\ref{eq:dchi2}. Per-night values are listed for the complete template only and for individual species we quote the combined value. 
\label{tab:optvsreal}}
\tablehead{
\colhead{Target / template} &
\colhead{$N_{\rm nights}$} &
\colhead{SNR$_{\rm planet}$} &
\colhead{$N_{\rm req}$} &
\colhead{$\Delta\chi^2$ (per night)} &
\colhead{$\Delta\chi^2$ (combined)} &
\colhead{$\sigma$\tablenotemark{a}} &
\colhead{$\sqrt{\Delta\chi^2}$ per transit}
}
\startdata
\cutinhead{WASP-76 b}
All          & 1 & 19.7 & 1 & 812.9 & 812.9 & 28.4 & 28.5 \\
\quad H$_2$O & \nodata & \nodata & \nodata & \nodata & 621.5 & 24.8 & \nodata \\
\quad CO     & \nodata & \nodata & \nodata & \nodata & 176.0 & 13.1 & \nodata \\
\quad OH     & \nodata & \nodata & \nodata & \nodata &  13.7 &  3.3 & \nodata \\
\cutinhead{WASP-77 A b}
All          & 2 & 6.2 & 1 & 24.8,\ 24.9 & 47.3 & 6.6 & 4.9 \\
\quad H$_2$O & \nodata & \nodata & \nodata & \nodata & 43.3 & 6.3 & \nodata \\
\quad CO     & \nodata & \nodata & \nodata & \nodata &  7.9 & 2.3 & \nodata \\
\cutinhead{HAT-P-11 b}
All          & 4 & 7.0 & 1 & 48.5,\ $-$13.7,\ 57.5,\ $-$4.5 & 83.2 & 8.9 & 4.6 \\
\quad NH$_3$ & \nodata & \nodata & \nodata & \nodata & 56.8 & 7.2 & \nodata \\
\quad CH$_4$ & \nodata & \nodata & \nodata & \nodata & 21.0 & 4.2 & \nodata \\
\enddata
\tablenotetext{a}{Obtained from the combined $\Delta\chi^2$ through Wilks' theorem with two degrees of freedom, referenced to the $S = 0$ model. The conversion assumes that the $N$ unmasked pixels entering the likelihood are independent, so these values should be read as upper bounds.}
\end{deluxetable*}
In this study we performed an optimistic visibility and detectability analysis for the entire population of confirmed exoplanets using \texttt{nlotsim}, as well as realistic detectability analyses for three exoplanets in the sample which were predicted to be easily detectable in transmission. This allows us to compare whether the optimistic predictions are borne out by the realistic simulations. Before doing that, we note that the way detectability is claimed differs between the two analyses. In the optimistic scenario no cross-correlation is performed and there is no retrieval of orbital parameters over a grid, so it is enough to claim that the exoplanet signal lies above a threshold set by the calculated noise when a given number of lines in a template is assumed to be resolvable after a perfect detrending procedure. For the realistic analysis we instead check the detectability of an injected exoplanet signal after detrending realistic nights of observation, followed by a cross-correlation analysis over a grid of $v_{\rm rest}-K_{\rm P}$. For this grid, detectability is assessed by comparing likelihood values to see how well a signal around the injected orbital parameters can be constrained and in turn stand out compared to all other grid values, thus isolating the signal itself. A $5\sigma$ level of detection in velocity grid space using the realistic analysis is therefore not perfectly comparable with an SNR$_{\rm planet} = 5$ detection obtained using our optimistic analysis, although both are intended to predict whether an exoplanet signal is `detectable'. Additionally, the two analyses also differ in their temporal baseline for best case detectability estimates. The initial demographic analysis adopts a fixed one-year window so that every planet in the sample is assessed over an identical period, whereas for the three realistic cases we select the highest-ranked events irrespective of the year in which they fall, since our purpose is to establish the best performance achievable for a given target rather than what any single year happens to offer.
\\
\\
To place the detectability comparisons on a quantitative rather than a binary footing, we supplement the confidence interval maps with a statistic that is closer in construction to SNR$_{\rm planet}$, in that it tests the presence of a signal against its absence rather than the localisation of one grid point relative to another. For each night we evaluate the likelihood of a no-signal model, obtained by setting $S = 0$ in Equation~\ref{logleq}, so that both $s_g^2$ and $R(s)$ vanish and $\log L$ reduces to $-(N/2) \log s_f^2$. This quantity depends only on the detrended data and is therefore common to every template and to every point of the $v_{\rm rest}-K_{\rm P}$ grid for that night. We define:
\begin{equation}
\Delta\chi^2 = 2 \left[ \log L_{\rm max} - \log L_{S=0} \right],
\label{eq:dchi2}
\end{equation}
which is additive across nights, and convert it to a significance through Wilks' theorem with two degrees of freedom. We note that this comparison is not formally nested, since the scale factor is held at $S = 1$ rather than fitted and the velocities $v_{\rm rest}$ and $K_{\rm P}$ are undefined under the no-signal hypothesis. Wilks' theorem is applied here only by convention since there is no guarantee that the distribution of $\Delta\chi^2$ asymptotically resembles a $\chi^2$ distribution with two degrees of freedom. We also stress that this significance is referenced to the no-signal model and is not the same quantity as the $\sigma$ levels of the confidence interval maps in Figures~\ref{fig:wasp76bdetect}, \ref{fig:wasp77abdetect} and \ref{fig:hatp11babdetect}, which measure the rejection of a grid point relative to the best-fitting point. However, because $\Delta\chi^2$ scales as the square of the signal-to-noise of the cross-correlation, the quantity $\sqrt{\Delta\chi^2}$ evaluated per transit is appropriate to compare against SNR$_{\rm planet}$, and we quote it in the final column of Table~\ref{tab:optvsreal}. A derivation of this relation from Equation~\ref{logleq} is given in Appendix~\ref{app:dchi2snr}.
\\
\\
For WASP-76 b, our demographic analysis identified it as among the best HRCCS targets in transmission for NLOT, with SNR$_{\rm planet} = 19.7$ in a single observing block, almost four times the detection threshold. The realistic analysis exceeds this since a single partial transit gives $\Delta\chi^2 = 812.9$ for the complete template, corresponding to $\sqrt{\Delta\chi^2} = 28.5$ per transit. H$_2$O and CO are independently recovered at $\Delta\chi^2 = 621.5$ and $176.0$, consistent with the tight and coincident contours in Figure~\ref{fig:wasp76bdetect} and with the precise abundances retrieved for both species. OH reaches only $\Delta\chi^2 = 13.7$, and its grid maximum falls away from the injected solution, which quantifies the weak and shifted signature already visible in Figure~\ref{fig:wasp76bdetect} and is consistent with the retrieval returning an upper limit for its abundance.
\\
\\
For WASP-77 A b and HAT-P-11 b, \texttt{nlotsim} predicts
SNR$_{\rm planet} = 6.2$ and $7.0$ respectively, so that both formally clear the threshold within a single block and Equation~\ref{eq:nevents} returns $N_{\rm req} = 1$ for each. The realistic analysis is less generous. For WASP-77 A b the two nights give $\Delta\chi^2 = 24.8$ and $24.9$
individually and $47.3$ in combination, so the two nights contribute almost equally and add coherently, as expected from the similar contour shapes in the top row of Figure~\ref{fig:wasp77abdetect}. The H$_2$O template alone accounts for $43.3$ of the combined $47.3$, confirming quantitatively the statement in Section~\ref{sec:w77detect} that almost all of the signal arises from cross-correlation with H$_2$O lines. CO behaves in the opposite way: the two
nights give $8.3$ and $7.0$ but their combination gives $7.9$, lower than either night alone, and the grid maxima of the two nights and of their sum fall at three mutually inconsistent positions. Incoherent addition of this
kind is the signature of a template matching noise rather than signal, and it is consistent with the retrieval returning only an upper limit on the CO abundance.
\\
\\
For HAT-P-11 b the four nights individually give $\Delta\chi^2 = 48.5$, $-13.7$, $57.5$ and $-4.5$ for the complete template, so that two of the four fall below the no-signal value despite the injected signal being identical in all four by construction. A negative $\Delta\chi^2$ arises when the variance contributed by the reprocessed template, $S^2 s_g^2$, exceeds twice the cross-covariance, $2 S R(s)$, so that the model costs more in added variance than its correlation with the residuals returns. We verified
that this does not reflect a difference in the quality of the four nights. The data variance $s_f^2$ agrees to within 5 per cent across them, and the injected transit depth is identical by construction. To check that the detrending treats the four nights alike, we detrended each night twice, once with the injected planet present and once with the planet removed but the same noise realisation retained. The difference between the two sets of residuals is the planetary signal as the pipeline actually delivers it, free
of noise, and its amplitude lies between 0.57 and 0.73 of the injected amplitude on all four nights, so the detrending attenuates the signal by a similar factor each time.
\\
\\
The four nights nevertheless differ because $R(s)$ in
Equation~\ref{logleq} receives two contributions (see Appendix \ref{app:dchi2snr}). One arises from the planetary signal correlating with the reprocessed template and is the quantity of interest. The other term arises from the noise residuals correlating with the same template by chance. Cross-correlating the noise-free planetary residual defined above against the reprocessed template isolates the first, and we find it to be the same on all four nights to within 20 per cent, worth $\Delta\chi^2 \approx 23$ per night. The second contribution averages to zero over many noise realisations, but on any single night it takes a definite value of either sign, and we measure its scatter across the four nights to be $\Delta\chi^2 \approx 30$, larger than the signal term itself. It is this term, rather than any property of the planet or of the observing conditions, that determines whether a given night returns a positive or a negative $\Delta\chi^2$. 
The same kind of variation is also seen in the single-molecule templates, where the four  CH$_4$ maxima of $49.9$, $-1.7$, $24.0$ and $-9.3$ fall at widely separated points of the grid, yet their sum of $21.0$ lies at the same grid cell as the combined detection using all molecules. Averaged over the four nights, the per-transit strength $\sqrt{\Delta\chi^2}$ is 4.6, close to the 4.9 obtained per transit for WASP-77 A b. However, both of these values are below the SNR$_\mathrm{planet}=5$ threshold expected of them from a single night, but nevertheless still count as detections since conventionally in HRCCS literature a signal-to-noise$>4$ counts as a detection, compared to the more conservative threshold of 5 we adopted for the optimistic demographic scenario. 
\\
\\
Taken together, the two analyses agree on the ordering of the three targets but not on the observational effort each requires. The demographic analysis with \texttt{nlotsim} places all three exoplanets at or above the SNR$_{\rm planet} = 5$ threshold within a single block, whereas the end-to-end simulations required two transits for WASP-77 A b and four for HAT-P-11 b before the orbital solution could be constrained unambiguously. This is expected, since every term entering SNR$_{\rm planet}$ is an upper bound: perfect removal of telluric contamination, shot noise as the only source of noise, a best-case observing window, and a fixed $N_{\rm lines} = 1000$ irrespective of the planet. WASP-76\,b exceeds the other two targets by a factor of 2.8 to 3.2 in SNR$_{\rm planet}$ but by a factor of 5.8 to 6.2 in $\sqrt{\Delta\chi^2}$ per transit, because an ultra-hot Jupiter with a dense forest of H$_2$O and CO lines is penalised by the fixed line count, while the weaker targets are additionally penalised by the loss of signal during detrending, which for HAT-P-11 b removes 27 to 43 \% of the injected signal before any cross-correlation is performed. A prediction that sits only marginally above SNR$_{\rm planet} = 5$ should therefore be read as indicating that several transits will be required in practice, rather than one, and we recommend that the single-block columns of Table~\ref{tab:census} be interpreted in that light.
\\
\\
There are two caveats to the significances quoted in Table~\ref{tab:optvsreal}. First, applying Wilks' theorem to Equation~\ref{logleq} assumes that the $N$ unmasked pixels entering the likelihood are independent. In reality, the effective number of independent points can be less than $N$ so the quoted significances should be read as upper bounds. The scale of the effect can be gauged from the species that our retrievals do not constrain: OH in WASP-76 b and CO in WASP-77 A b, for which only upper limits in abundances are obtained, convert to $3.3\sigma$ and $2.3\sigma$ respectively. Values at this level should therefore not be interpreted as detections. Second, $\Delta\chi^2$ is defined against one particular reprocessed template and therefore measures the detectability of the line forest assumed in that template, whereas SNR$_{\rm planet}$ is computed from bulk system properties with a fixed $N_{\rm lines} = 1000$ for every planet. The two are expressed in the same units and both test a signal against its absence, but they are not interchangeable, and Table~\ref{tab:optvsreal} should be read as a consistency check on the ordering and approximate scale of the optimistic predictions rather than as a calibration of one quantity against the other.
\\
\\
Finally, we note that the combined HAT-P-11 b detection at $\Delta\chi^2 = 83.2$ and the broad contours in the lower left panel of Figure~\ref{fig:hatp11babdetect} are not in conflict. Those contours measure the rejection of a grid point relative to the best-fitting point, and therefore describe how sharply the orbital solution is localised, which the $K_{\rm P}$-$v_{\rm rest}$ degeneracy limits for a planet whose transit covers only a small fraction of its orbit. The data can thus strongly prefer the presence of a signal while constraining its position along the degeneracy ridge only weakly.

\subsection{Limitations} \label{limitations}
Since \texttt{nlotsim} and \texttt{Ratri} both use throughputs and instrumental configurations based on spectrographs operating in current 3.5\,m telescopes instead of what would be actually feasible at NLOT, this manuscript stands strictly as an exploratory analysis of the range of exoplanets whose atmospheres a current generation spectrograph on NLOT can detect, and thus motivate the inclusion of such an instrument if and when the construction of the telescope is approved. Even with this assumption, there are several limitations within the construction of both \texttt{nlotsim} and \texttt{Ratri} which can skew the results of the analysis performed here. For \texttt{Ratri}, these limitations have been talked about in detail in both \citet{dash2025detectability} and \citet{dash2026probing}, so we will only list out the main limitations of \texttt{nlotsim} below:
\begin{itemize}
    \item For calculating the visibilities of an exoplanet host and the Sun, we have used simple closed-form equations to speed up calculations by a thousandfold compared to a case where \texttt{astropy} or \texttt{astroplan} (which is part of the night selection component in \texttt{Ratri}) are used over the entire exoplanet catalogue instead. A preliminary analysis to compare the visibility calculations of some selected targets like WASP-76\,b found that the values for astronomical twilight times and observable hours from the location of NLOT match quite well (within a few seconds and within 0.2\% respectively), with much of the difference lying in the calculation of rise and set times of targets (difference of a minute). This was found to be a result of the closed-form equations taking the RA and Dec directly from the downloaded exoplanet catalogue as inputs where those values are defined at the J2000 epoch. \texttt{astropy} takes the effect of precession of the Earth's axis during calculation, which makes it more accurate in the visibility times it calculates. In the future we will take into account the effect of precession for both RA and Dec to reduce this discrepancy for each target, but at the expense of some loss in the speed-up in computation.
    \item The SNR$_\mathrm{planet}$ calculation assumes that shot noise is the only source of noise. In reality, read-out noise, dark current noise and noise due to photons from the thermal background (at bands $K$ and beyond) will pull down the actual SNR even further, but the first two terms are negligible in the case where the exposure times are high enough that photon noise error is indeed the dominant source of error by far. This accounts for almost all the cases we have simulated here.
    \item For the same calculation, we have made certain assumptions to calculate the exoplanet contrast with respect to its host star. For the case of transmission, we have not looked at each target individually to check whether any of them have any atmospheric measurements to indicate a mean molecular weight, but have instead assigned a value based on the exoplanet class. For Jovians, sub-Jovians and sub-Neptunes it is reasonably accurate to assume a H$_2$-He rich atmosphere, but for super-Earths and rocky exoplanets there can be cases very different compared to the single value of MMW of 18 for a H$_2$O rich atmosphere we have assumed here. Many of these exoplanets are close-in and thus might not even host an atmosphere or very high MMW atmospheres (which will reduce their transmission contrasts and hence their SNR$_\mathrm{planet}$). For sub-Neptunes, we have used a MMW of 2.3, but the smaller sub-Neptunes with mixed envelopes can have higher MMWs, which will again reduce their SNR$_\mathrm{planet}$. Similarly, we have calculated the flux ratio in emission at a single wavelength of 2.159\,$\mu$m for ease of calculations and also because the planet-to-star contrast increases towards the longer wavelengths. In such cases, the SNR$_\mathrm{planet}$ calculated here are upper limits and only for the \emph{K}-band. In the interactive version of \texttt{nlotsim} we have provided the option to calculate SNR$_\mathrm{planet}$ across \emph{Y, J, H} and \emph{K} bands (and for different throughputs across all bands depending on a selected few current instruments) thus providing a more comprehensive estimate across the proposed wavelength range of NLOT.
    \item The number of resolved lines in the SNR$_\mathrm{planet}$ calculation has been assumed ad hoc to be 1000. This might be a correct order of magnitude estimate for atmospheric spectral templates constructed for exoplanets with the largest scale heights with many different molecules contributing to a massive forest of lines. This is unlikely to be true for smaller exoplanets where only a few (or no) lines can be resolved and can thus pull down the SNR estimates for such exoplanets. In this study we find that the proposed high-resolution spectrograph at NLOT is expected to be sensitive to a small fraction of sub-Neptunes and super-Earths even with a large scale year long observing campaign with our assumption of the number of lines. Thus, for that population of exoplanets, we note that our SNR$_\mathrm{planet}$ is a strict upper limit. Coupled with the point about MMWs above, the 117 sub-Neptunes that we report as being potentially detectable in transmission over a year should be considered as an upper limit rather an an exact figure.
    \item We have assumed a constant resolution of 60,000 for our instrument for this study. Changing the resolution changes the velocity resolution threshold that is used as a velocity spread cut-off for exoplanets observable in emission and hence changes the number of slow moving exoplanets that can be potentially detectable using the instrument. A larger resolution allows more long-period exoplanets in and vice-versa. Since the resolution also changes the size of the resolution element, it also changes $t_\mathrm{smear}$ and $t_\mathrm{sat}$ values that need to be considered while determining the actual exposure time. A smaller resolution value means a larger resolution element. For a fixed detector size, this element would proportionally span across more pixels, so that the photon rate per pixel and thus the saturation rate remains the same. However, in this study we have used a fixed value of 2 pixels per resolution element per resolution element. In such a case, the photon rate per pixel increases and the saturation rate decreases. A larger resolution element also corresponds to a larger velocity resolution, thus allowing longer exposure times without the exoplanetary lines being smeared. Thus, the resolution of an instrument affects the threshold in the $|\Delta v_{\rm pl}|$ axis with a lower resolution moving the threshold further right resulting in a lower sample of exoplanets having a good emission window. Realistically, a smaller resolution closer to 25,000 can also make HRCCS analysis difficult as the line cores start blending together. The interactive version of \texttt{nlotsim} can already account for different instrumental resolution as input to calculate the actual exposure time, but we do not perform a detailed comparative analysis at various instrumental resolutions in this study.
    \item Another limitation comes from the downloaded  PSCompPars catalogue. Several non-transiting exoplanets have no inclination value (1259 or 1636 in total). For these, we assume a default $i = 90^\circ$, which means that their $K_\mathrm{P}$ and hence the velocity spread is an upper limit. However, out of the 1259, only 51 eventually qualify for an emission window and 17 of these are detectable in that window (out of a total of 268 exoplanets), and 28 over the full year (out of a total of 502 exoplanets). We stress that for this small sample of non-transiting but predicted to be detectable candidates, the prediction of detectability must be taken with caution. Similarly, the PSCOMPars table fills in its radius or mass values with a mass-radius relationship. In cases where M$_\mathrm{P}\sin i$ has been used to compute the radius, the gravity is a lower limit and hence the transmission scale height is an upper limit.
    \item We have not considered the effect of the changing position of the Moon across the night sky while calculating which nights are good for observing exoplanet hosts. If the Moon is close in terms of angular separation to the target during some portion of the night, the observation needs to be interrupted so as to not saturate the detectors. In such cases, the SNR$_\star$ is reduced compared to the value calculated without the Moon's presence and thus in turn reduces SNR$_\mathrm{planet}$ as well. So, the median observable night that we consider to calculate both values also represent an upper limit.
    \item The assumption of R $=$ 60,000 is ad-hoc and not based on any instrumental simulations. Reaching this resolution in smaller 3.5\,m class telescopes like at TNG and CFHT (the locations for GIANO and SPIRou respectively) needs smaller beam sizes. For a telescope the size of the one proposed at Hanle, this beam size would need to be much larger. For a constant resolving power over the course of an observation, a fibre-fed instrument like SPIRou with a minimum 4K$\times$4K detector array might be more appropriate, rather than a slit-fed spectrograph configuration with a 2K$\times$2K detector array akin to GIANO. However, detailed simulations incorporating image slicers at the pupil, adaptive optics, and a variety of beam sizes and detector configurations resulting in theoretically possible values of throughputs and resolution for the spectrograph mounted on the 13.7\,m telescope at Hanle is left for a future study and will subsequently be incorporated into both \texttt{nlotsim} and \texttt{Ratri}.
\end{itemize}

\section{Conclusion}\label{conclusion}
In this study we have constructed a simple and fast detectability simulator called \texttt{nlotsim} to quantify the exoplanet parameter space which would be amenable to detection and characterisation with HRCCS analysis using data from a fibre-fed Echelle grating based high-resolution spectrograph covering the \emph{Y, J, H} and \emph{K} bands mounted on a proposed 13.7\,m diameter telescope (NLOT) at Hanle in India. 
\begin{itemize}
    \item We find that such a telescope has easy access to a diverse and substantial portion of all confirmed exoplanets (5308 out of 6451 for this study) covering all exoplanet classes (64 ultra-hot Jovians, 1429 Jovians, 426 sub-Jovians, 2030 sub-Neptunes, 1140 super-Earths and 212 rocky exoplanets), and includes the relatively densely populated sky regions of the Kepler and K2 fields. While not all potentially observable nights for the exoplanetary hosts will be actually observable, since \citet{anupama202210} state that about 72\%  of nights at Hanle are actually usable, it still represents a potentially attractive option for the Indian community to get access to high quality high-resolution datasets to potentially detect and characterise atmospheres of exoplanets. Such an instrument can thus help the Indian community gain valuable in-house experience in the analysis of such datasets to augment their role as part of the TMT consortium.
    \item Not all the visible exoplanets would however be detectable. We create qualifying windows for making transmission spectroscopic observations covering at least 50\% of the transit with 30\,min of out-of-transit time and find that 46 ultra-hot Jovians, 551 Jovians, 253 sub-Jovians, 1548 sub-Neptunes, 1013 super-Earths and 189 rocky exoplanets present at least one good observable window. However, out of this population, only 131 exoplanets, comprising of 13 ultra-hot Jovians, 97 Jovians, 14 sub-Jovians and 7 sub-Neptunes are able to have SNR$_\mathrm{planet}\geq5$ within that single window. If year-long surveys are done, the total detectable population in transmission rises to 519 with 117 sub-Neptunes and 3 each of super-Earths and rocky exoplanets also becoming detectable. Hence, while shorter period Jovian sized exoplanets would be the easiest exoplanets to be detectable using an infra-red spectrograph at NLOT, long surveys can extend this limit to smaller and cooler sub-Neptunes and rocky exoplanets as well.
    \item We similarly construct qualifying observing windows for emission observations to look at the dayside of exoplanets over the orbital phases extending from first to second quadrature, while fixing the maximum velocity spread to be calculated within a 4\,h block. We find that 49 ultra-hot Jovians, 475 Jovians, 105 sub-Jovians, 447 sub-Neptunes, 634 super-Earths and 137 rocky exoplanets have at least one good qualifying window. But the signal contrast in emission and a much stricter velocity spread requirement in emission to be above 3$\times$ the velocity resolution element of the spectrograph means that mostly short period and hot exoplanets comprising of 45 ultra-hot Jovians and 222 hot-Jovians (and 1 sub-Neptune) have SNR$_\mathrm{planet}\geq5$ at a velocity spread greater than the set velocity resolution threshold using a 60,000 resolution spectrograph. If observations are extended over a year, 502 exoplanets can be detectable in total with 49 ultra-hot Jovians, 394 Jovians, 20 sub-Jovians, 23 sub-Neptunes and 16 super-Earths becoming detectable. Thus, similar to the case of transmission, while hot Jovian exoplanets would be the easiest to be detected using emission spectroscopy, with longer duration surveys, a small population of hotter sub-Neptunes and super-Earths (but no rocky exoplanets) can also become potentially detectable. The resolution of the instrument also has an effect on the sample size for emission spectroscopy, so the final resolution of the spectrograph will determine how many exoplanets would actually be detectable. 
    \item To test these population-level predictions made using \texttt{nlotsim}, we simulated close-to-realistic observing nights for three exoplanets - an ultra-hot Jupiter WASP-76\,b, a hot Jupiter WASP-77\,A\,b and a sub-Jovian HAT-P-11\,b - that are predicted to be detectable in transmission. In all three cases, the end-to-end simulations recover the atmospheric signal at or close to the injected exoplanetary orbital parameters ($v_\mathrm{sys}-K_\mathrm{P}$), confirming the predictions made by \texttt{nlotsim} that all three exoplanets would be detectable. However, WASP-77\,A\,b and HAT-P-11\,b require combining 2 and 4 nights compared to the 1 best-case night window as initially predicted to recover significantly tight constraints on the orbital parameters and stand out appreciably compared to a no-planet case. Characterising these atmospheres through free-chemistry retrievals, however, proved a bit more challenging.
    \item The ultra-hot Jupiter WASP-76\,b is easily detected both with a spectral template having all molecular lines and with spectral templates constructed assuming only the presence of H$_2$O and CO. Assumption of only OH leads to a weak signature with the injected parameters being within 2$\sigma$ contours. This exoplanet is also easily characterisable using a free-retrieval analysis with the retrieved abundance values being  overall close to the injected abundance values used to construct its atmospheric spectral template. However, we still see small shifts in the orbital velocities similar to previously seen shifts with analysis of real data in the literature, and a depletion in the retrieved abundance of H$_2$O compared to its injected value by $>$2$\sigma$. This also causes a higher retrieved C/O value compared to the injected (0.91 versus 0.82). We hypothesise that this depletion of H$_2$O is caused due to the retrieval of a hotter than expected P-T profile in the region most sensitive to our retrieval.
    \item The hot Jovian WASP-77\,A\,b is detected as predicted using the complete spectral template, as well as an H$_2$O only template, but needs two simulated nights to place tight constraints on the retrieved orbital parameters. With a free-retrieval analysis with the same two synthetic nights of observations, we again find a hotter than expected P-T profile in the region most sensitive to our retrieval, causing the retrieval of a lower than expected scale factor, while having the injected abundances of H$_2$O and CO being compatible within 1$\sigma$ with their retrieved values.
    \item For the case of HAT-P-11\,b we find that the injected signal is marginally detectable with each of the four synthetic nights of observations, which is not fully compatible with the prediction of \texttt{nlotsim} that this planet sits modestly above the SNR$_\mathrm{planet}=5$ threshold within a single best-case transmission observing block. Combining these observations places much tighter constraints on the retrieved orbital parameters with the spectrum with all molecules included, as well as using the template spectra generated assuming the presence of just NH$_3$ and CH$_4$. A free-retrieval analysis using these four nights then shows a consistently hotter P-T profile than expected by about 400\,K, continuing the trend also seen for the other two exoplanets, suggesting a possible bias of our pipeline towards preferring hotter $T_\mathrm{eq}$ values. The retrieved values of CH$_4$ and NH$_3$ showcase strong correlation with the injected values lying at the edge of the 1$\sigma$ contour for this correlation. However, we retrieve a lower value of the scale factor than expected, which compensates for the deeper line depths for the spectral lines produced otherwise.
\end{itemize}  

\begin{acknowledgments}

S.D. acknowledges support through a postdoctoral fellowship from the Université Paris Cité. L.M. acknowledges financial support from the Department of Atomic Energy (DAE), Government of India, through the NISER project RNI 4011. L.M. also gratefully acknowledges the International Centre for Theoretical Sciences (ICTS) for hosting the program “Exploring Exoplanets: The Journey to Discover New Frontiers and Habitable Worlds” (ICTS/EXOPLANETS2026/03), which provided a valuable platform for scientific discussions related to the National Large Optical-Infrared Telescope (NLOT). L.M. especially thanks Maheswar Gopinathan (Indian Institute of Astrophysics, Bengaluru) for his enthusiastic encouragement of this study, which will help pave the way for future exoplanet science with NLOT. L.M. also thanks Joe P. Ninan and Manoj Puravankara (Tata Institute of Fundamental Research, Mumbai), Prashant Pathak (Indian Institute of Technology Kanpur), Thirupathi Sivarani (Indian Institute of Astrophysics, Bengaluru), and Anandamayee Tej (Indian Institute of Space Science and Technology, Thiruvananthapuram) for insightful discussions on NLOT on many occasions. This research has made use of the NASA Exoplanet Archive, which is operated by the California Institute of Technology, under contract with the National Aeronautics and Space Administration under the Exoplanet Exploration Program.
\\
\\
Anthropic Claude Opus 5 was used to aid in finding relevant literature with the equations needed for simulations of visibilities of exoplanets and the Sun, which have all been properly referenced in this manuscript. Additionally, the same LLM was used to aid in code development and error handling, draft the template for Tables \ref{tab:retrievals}, \ref{tab:optvsreal} and \ref{tab:census} and prepare (supervised) python scripts for figure generation following the IOP Publishing guidelines stated at \url{https://publishingsupport.iopscience.iop.org/ethical-policy-journals/#generative-ai-tools}. No LLMs were used while writing the first draft of the manuscript, but Claude Opus 5 was subsequently used for proof-reading, removing minor typos and editing Section \ref{demographics}, Section \ref{sec:optvsreal}, Appendix \ref{Nthresh} and Appendix \ref{app:dchi2snr}. The authors have verified all results and accept responsibility for the intellectual integrity of the work presented in this manuscript.

\end{acknowledgments}

\begin{contribution}

S.D., D.D., L.M. were responsible for initiation and development of the idea of this manuscript after being encouraged by discussions at the Exploring Exoplanets program conducted at ICTS as mentioned in the Acknowledgements. S.D. was responsible for building \texttt{nlotsim} and performing all the scientific analyses about observabilities and detectabilities. D.D. was responsible for generating the chemistry and P-T profiles of all exoplanets considered in this study, and for running the free-chemistry retrievals based on S.D.'s inputs. S.D. wrote the first draft of this manuscript, which was then subsequently revised critically by all three authors.


\end{contribution}

%


\newpage
\appendix
\section{Census of detectable exoplanets}
We list the number of exoplanets that are either detectable using HRCCS in transmission or emission using a high resolution spectrograph mounted at NLOT in Table \ref{tab:census}. We have added the number of qualifying exoplanets over individual observing blocks, as well as throughout the year (akin to large observing campaigns), grouped by the planetary classes.

\begin{deluxetable*}{lrrrrrrrr}
\tablecaption{Number of confirmed exoplanets detectable by a high-resolution spectrograph with $R = 60,000$ mounted at NLOT, by planet class.  Each column is a subset of the one before it.  `Visible' means the target host lies below airmass 2 during astronomical night at some point in the year.  `Window' columns for transmission and emission events require at least one observing opportunity satisfying the criteria of Section \ref{nightnumber}.  The SNR columns have a threshold of $\mathrm{SNR}_\mathrm{planet} > 5$ with an assumption of $N_\mathrm{lines} = 1000$; the (yr) columns co-add every opportunity in the year and are a $\sqrt{N}$ upper bound.\label{tab:census}}
\tablehead{\colhead{Class} & \colhead{In catalogue} & \colhead{Visible} & \colhead{Tr. window} & \colhead{Tr. SNR$>$5} & \colhead{Tr. SNR$>$5 (yr)} & \colhead{Em. window} & \colhead{Em. SNR$>$5} & \colhead{Em. SNR$>$5 (yr)}}
\startdata
Ultra-hot Jovian & 93 & 64 & 46 & 13 & 34 & 49 & 45 & 49 \\
Jovian & 2113 & 1429 & 551 & 97 & 304 & 475 & 222 & 394 \\
Sub-Jovian & 515 & 426 & 253 & 14 & 58 & 105 & 0 & 20 \\
Sub-Neptune & 2277 & 2030 & 1548 & 7 & 117 & 447 & 1 & 23 \\
Super-Earth & 1215 & 1140 & 1013 & 0 & 3 & 634 & 0 & 16 \\
Rocky & 231 & 212 & 189 & 0 & 3 & 137 & 0 & 0 \\
Unclassified & 7 & 7 & 0 & 0 & 0 & 0 & 0 & 0 \\
\hline All classes & 6451 & 5308 & 3600 & 131 & 519 & 1847 & 268 & 502 \\
\enddata
\end{deluxetable*}

\section{Number of events needed to reach the detection threshold} \label{Nthresh}

\begin{figure*}
    \centering
    \includegraphics[width=\linewidth]{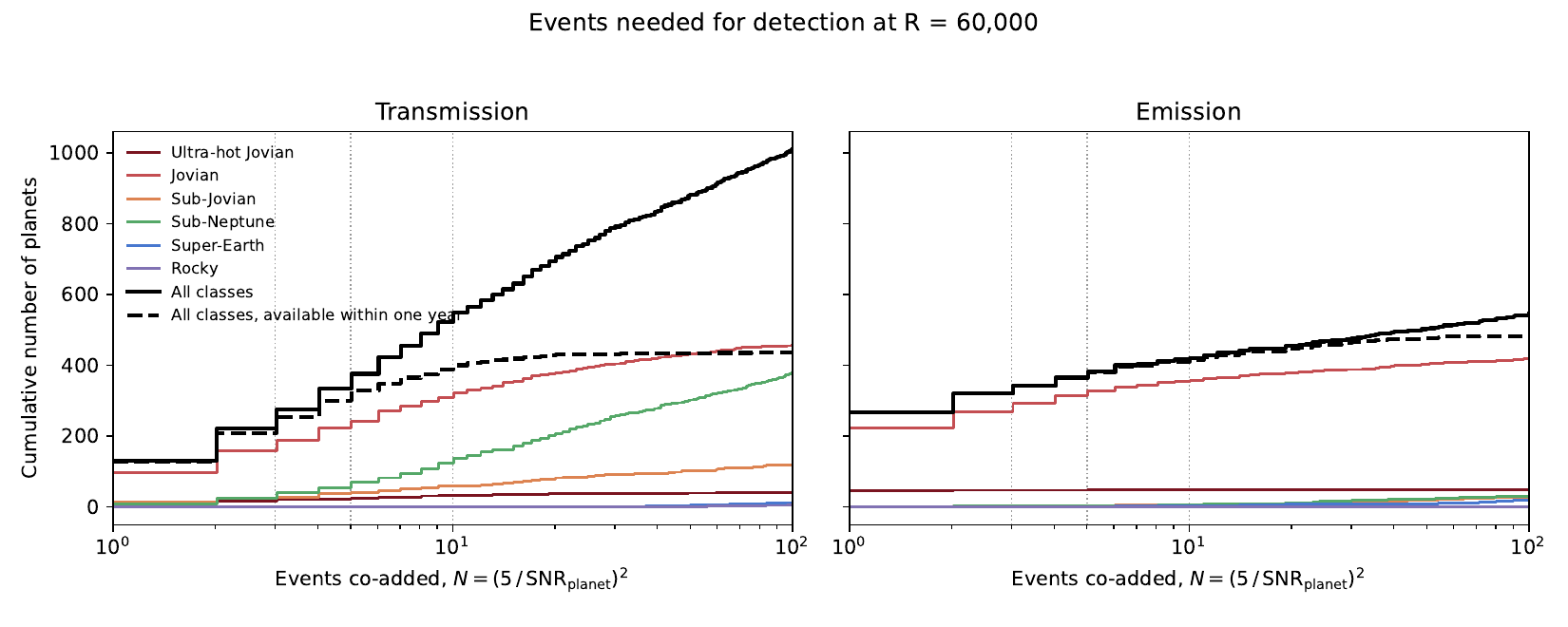}
    \caption{Cumulative number of confirmed exoplanets reaching $\mathrm{SNR_{planet}} = 5$ as a function of the number of co-added events, for transmission (left) and emission (right). Solid lines give the number reaching the threshold within a given number of events, separated by planet class with the total for all classes in black. The dashed black line additionally requires that this many events are available within a year from Hanle, after applying a 72\% usable-night fraction reported in \citet{anupama202210}. Dotted vertical lines mark 3, 5 and 10 events.}
    \label{fig:eventstillN}
\end{figure*}

The $\mathrm{SNR_{planet}}$ values in the bottom row of Figure \ref{fig:snrplots} scale the single-event value by $\sqrt{N_\mathrm{events}}$, where $N_\mathrm{events}$ is the total number of qualifying opportunities within the year. This is a strict upper limit since it assumes that every event produces the same $\mathrm{SNR_{planet}}$ as the best block of the year. Figure \ref{fig:eventstillN} inverts that assumption by calculating the number of events needed to reach the detection threshold of SNR$_\mathrm{planet}=5$. We only use exoplanets which have at least one qualifying window in the mode of observation. The number of events needed can be calculated using the relation:
\begin{equation}
N = \left\lceil \left( \frac{5}{\mathrm{SNR_{planet,single}}} \right)^{2} \right\rceil , \label{eq:nevents}
\end{equation}
where $\mathrm{SNR_{planet,single}}$ is the value plotted in the top row of Figure \ref{fig:snrplots}. Exoplanets already above the SNR threshold in a single event have $N = 1$, so the curves at $N = 1$ have the same value as the ones listed in the single-block columns of Table \ref{tab:census}.
\\
\\
The solid curves give the cumulative number of exoplanets reaching the threshold within a given number of co-added events, separated by planet class. The dashed curves additionally require that the exoplanet actually has that many events available within the year, obtained by multiplying its number of qualifying windows by the 72\% usable-night fraction reported for Hanle by \citet{anupama202210}. The separation between the solid and dashed curves therefore measures how much of the nominal year-long population is inaccessible for scheduling reasons alone. We note that $N$ as defined here remains a lower limit on the observational effort required. Individual events differ in airmass, block length and velocity coverage, so not every event contributes at the level of the best case event to satisfy the $\sqrt{N}$ scaling.

\section{Planet class wise visibility window at Hanle}
\begin{figure*}
    \centering
    \includegraphics[width=\linewidth]{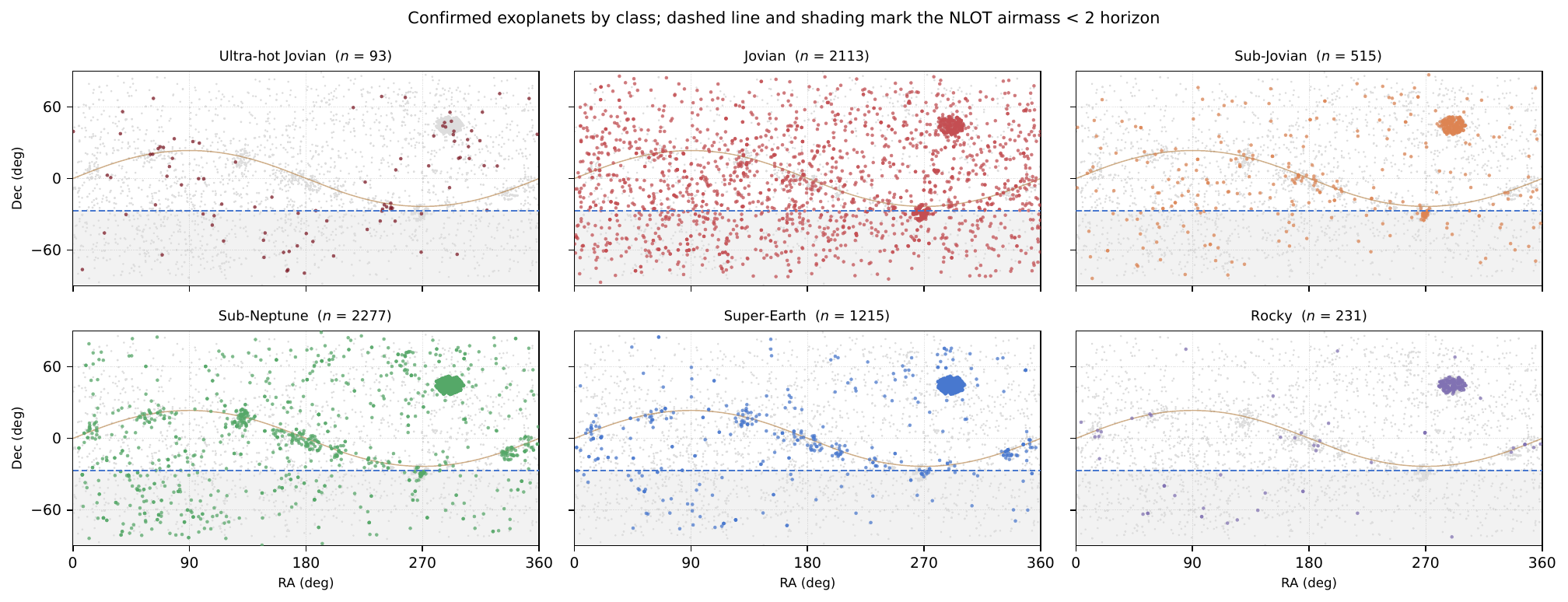}
    \caption{The visibility window in declination of exoplanet targets from the location of NLOT for the list of confirmed exoplanets, now grouped (and coloured) by the exoplanet classes as defined in Section \ref{pscompars}.}
    \label{fig:visplotclass}
\end{figure*}

Similar to the distribution of exoplanets across the sky with the airmass limit shown in the bottom panel of Figure \ref{fig:worldspectrographs}, we make similar plots in Figure \ref{fig:visplotclass} showcasing the distribution of each exoplanet class. As expected, a high proportion of all exoplanets come from the Kepler and K2 fields which are both accessible at Hanle. Since this includes almost all exoplanet classes, there is a good sampling of all exoplanet classes from the location of NLOT.

\section{Plots for signal contrast}
\begin{figure*}
    \centering
    \includegraphics[width=\linewidth]{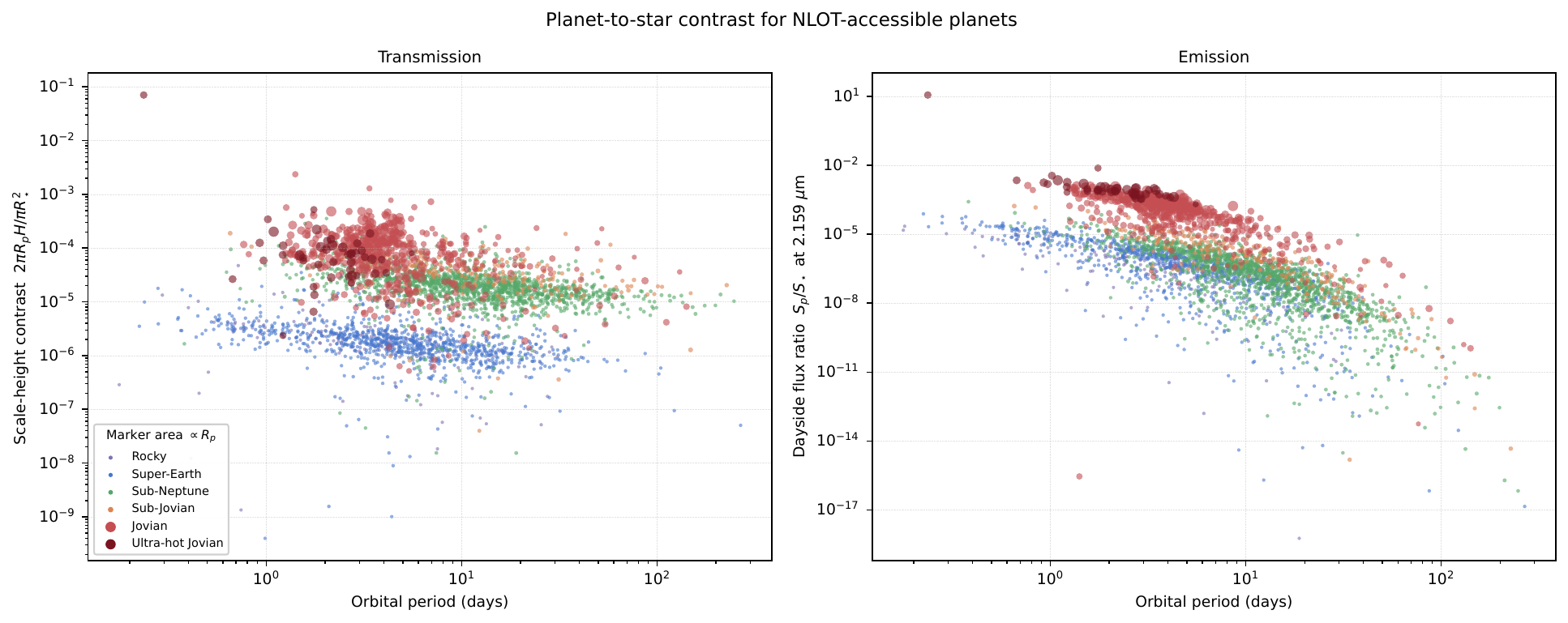}
    \caption{The signal contrast between the exoplanet and its host star in (left) transmission and (right) emission. For transmission, we have assumed that rocky exoplanets and super-Earths have water rich atmospheres, while more massive exoplanets have H$_2$-He dominated atmospheres. The flux ratio in emission comes from assuming blackbodies at the effective and equilibrium temperatures for the star and exoplanet respectively, with these values and their radii obtained from the downloaded archive data. Hot and ultra-hot Jovians always have the best signal contrasts whereas rocky exoplanets and super-Earths have the worst. The contrast also increases with decreasing orbital period which means that the ultra-hot rocky and super-Earth population also have better contrasts in emission due to their high equilibrium temperatures. We note that for flux ratios in emission we have simply calculated the contrast at a particular wavelength of 2.159\,$\mu$m, but a more robust scaling will need an integration of the black body spectrum over the wavelength before division.}
    \label{fig:scaleplots}
\end{figure*}
The exoplanet is a much fainter source of signal compared to its host star. Thus, knowing the signal contrast between the planetary companion and its host star is essential to understand if the exoplanet signal can stand out compared to the expected photon-dominated noise during each observation. The larger the value of this contrast, the easier it is to observe the exoplanet. From figure \ref{fig:scaleplots}, it is easy to see that larger-sized and shorter period exoplanets with the largest scale heights (in transmission) and highest equilibrium temperatures (in emission) have the best contrasts with respect to their host stars and hence should be the easiest to detect if the host star is reasonably bright. 

\section{Justification for fixing $\log(S) = 0$}\label{app:logs}
\begin{figure}
    \centering
    \includegraphics[width=\linewidth]{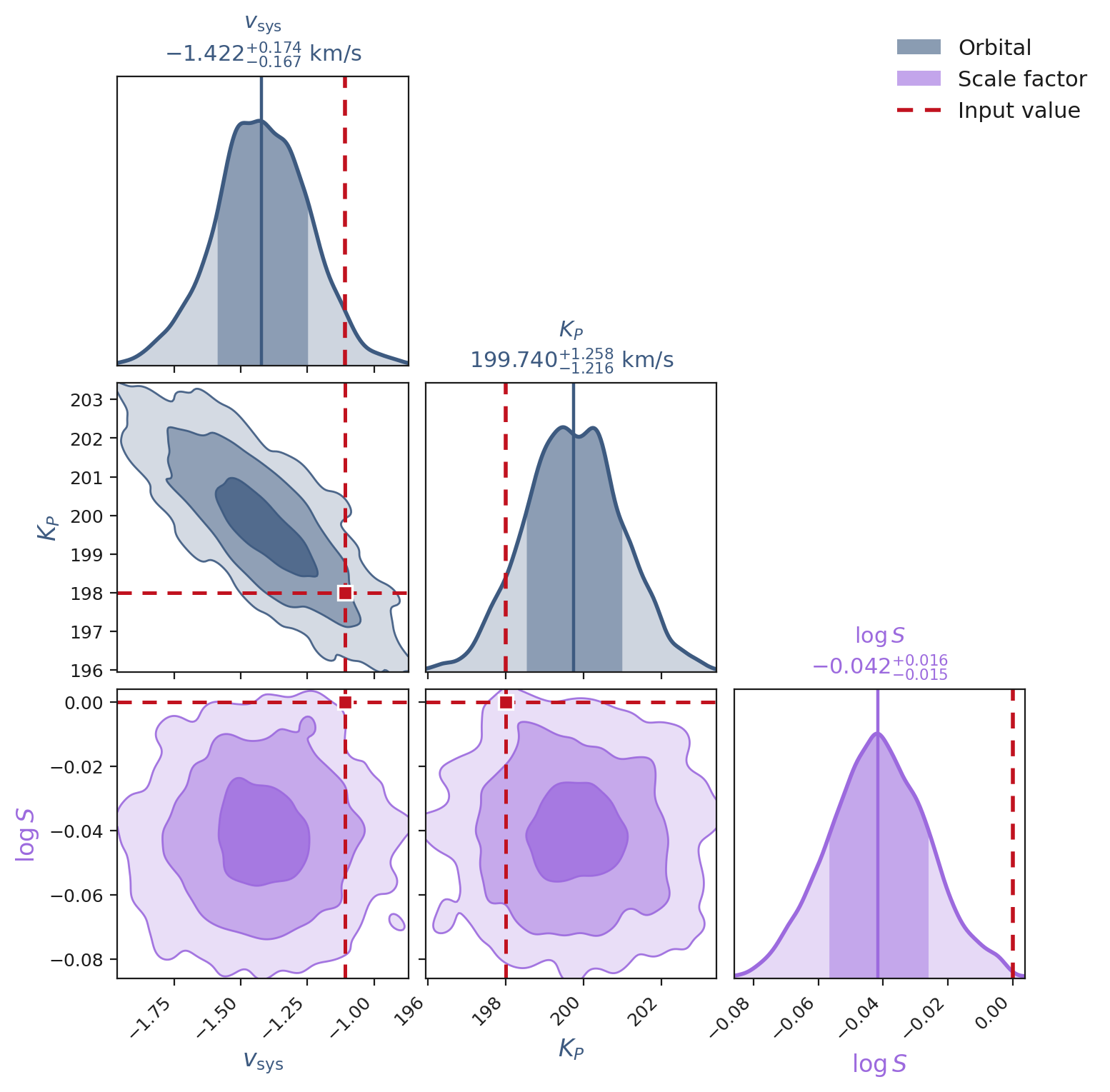}
    \caption{A 3-parameter retrieval corner plot for WASP-76\,b showcasing a retrieved value of $\log(S)$ very close to zero, indicating a preferred scale factor of $\sim$1 as expected from reprocessing our model templates before cross-correlation with detrended datasets.}
    \label{fig:3compocornerplotwasp76b}
\end{figure}
In Figure \ref{fig:3compocornerplotwasp76b}, we perform a 3-parameter retrieval to showcase that our detrending procedure with reprocessing the template to be cross-correlated against retrieves the scale factor at which the exoplanet signal was injected ($S=1$) by Doppler-shifting it across exposures from using its archival orbital parameters ($v_\mathrm{sys}$ and $K_\mathrm{P}$). For the specific case of WASP-76\,b, we are able to retrieve the injected signal exactly at its injected orbital parameters and get the retrieved value of $\log(S)$ to be very close to 0. This motivates our usage of $S=1$ to calculate the likelihood values across the entire grid in the detection plots in Figures \ref{fig:wasp76bdetect}, \ref{fig:wasp77abdetect} and \ref{fig:hatp11babdetect}.

\section{Free-retrievals}
\begin{figure}
    \centering
    \includegraphics[width=\linewidth]{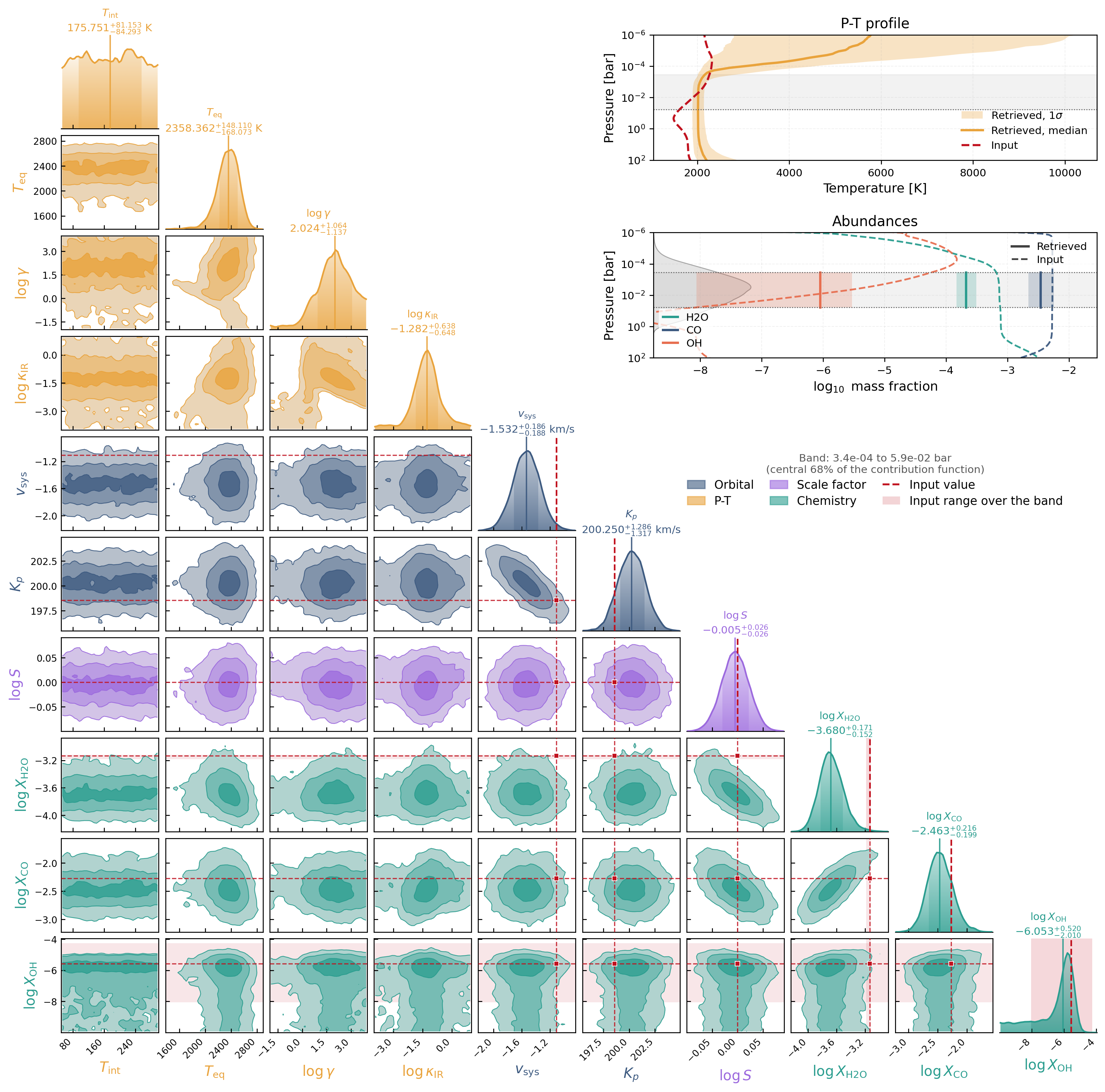}
    \caption{A free-retrieval corner plot and the retrieved median P-T profile with 1-$\sigma$ contours for the case of one partial simulated transit with WASP-76\,b.}
    \label{fig:wasp76bfreeret}
\end{figure}

\begin{figure}
    \centering
    \includegraphics[width=\linewidth]{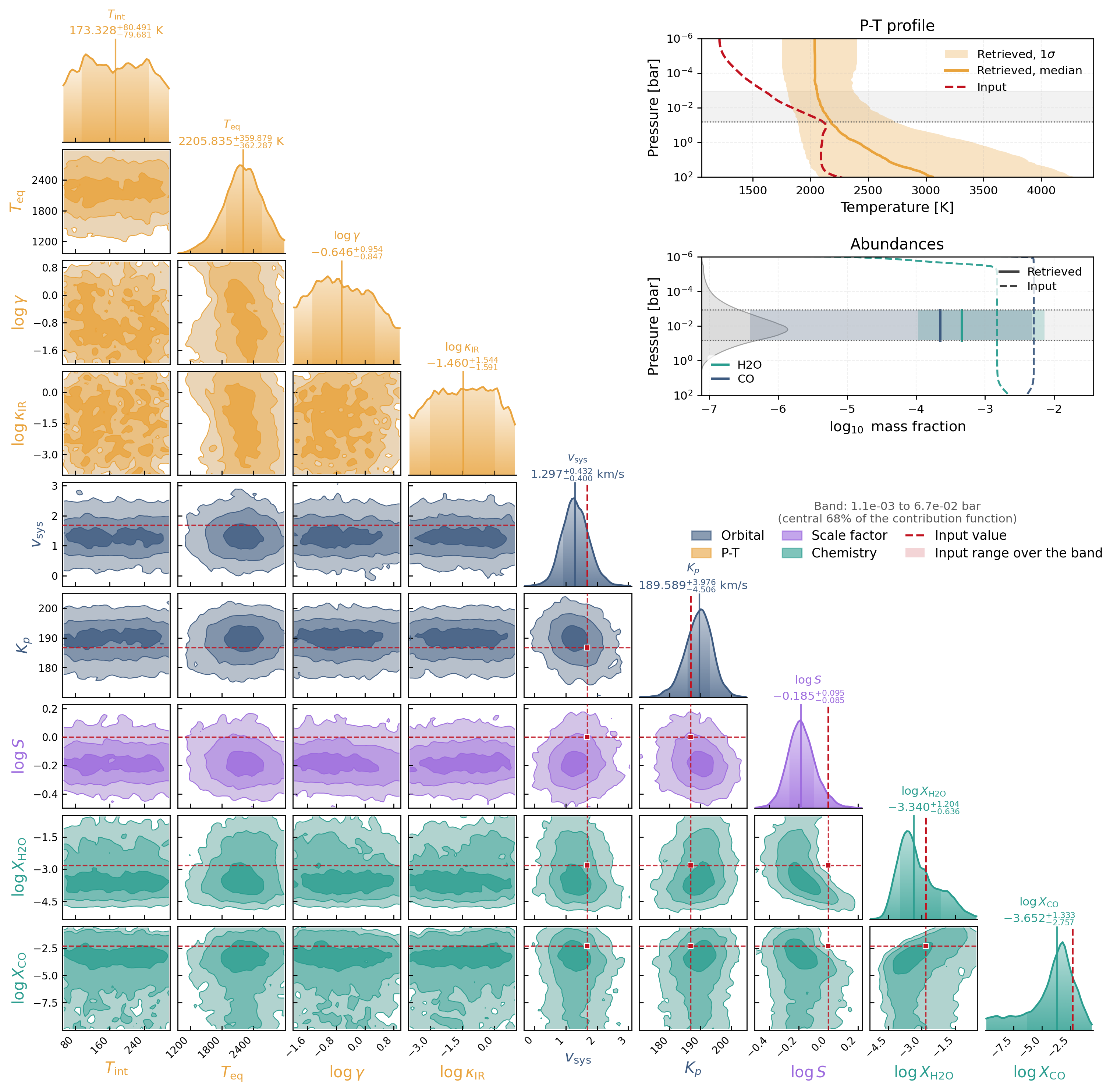}
    \caption{A free-retrieval corner plot and the retrieved median P-T profile with 1-$\sigma$ contours for the case of two simulated transits with WASP-77A\,b.}
    \label{fig:wasp77abfreeret}
\end{figure}

\begin{figure}
    \centering
    \includegraphics[width=\linewidth]{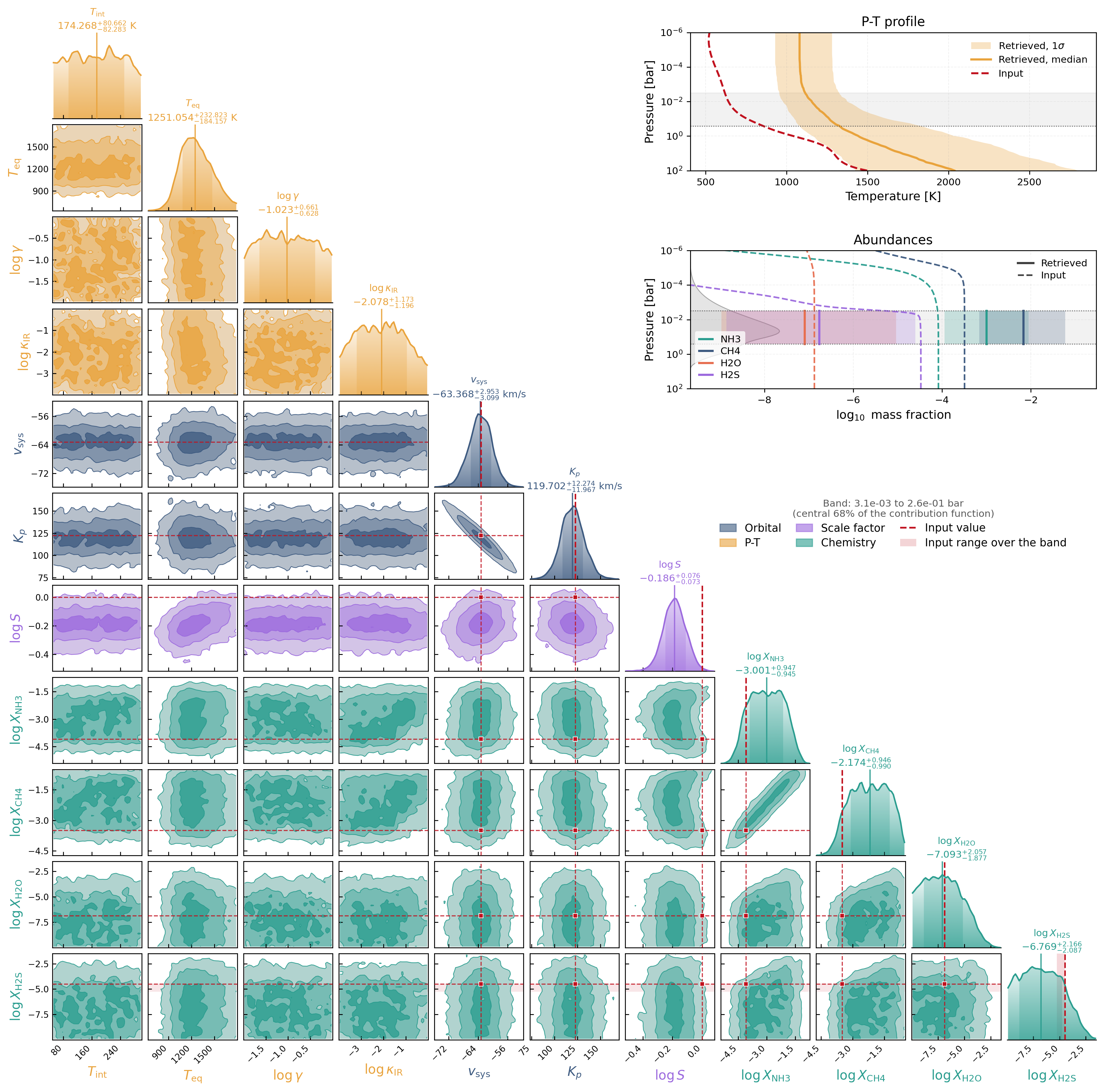}
    \caption{A free-retrieval corner plot and the retrieved median P-T profile with 1-$\sigma$ contours for the case of four simulated transits with HAT-P-11\,b.}
    \label{fig:hatp11bbfreeret}
\end{figure}

While the atmospheres of all of our exoplanets considered in this study can be detected using either the entire template spectrum or with the spectra of individual molecules expected in their atmosphere, they do not indicate anything about the physical and chemical structure of these atmospheres. Thus, we perform free-retrievals for all these exoplanets using Guillot P-T profiles and vertically uniform abundances to check if the retrieved abundances of chemical species and equilibrium temperatures are comparable to the values used to produce the spectral templates used for injected exoplanet signals. From Figures \ref{fig:wasp76bfreeret}, \ref{fig:wasp77abfreeret} and \ref{fig:hatp11bbfreeret}, we see that such an analysis works quite well for all three exoplanets but has some notable deviations from injected values primarily caused due to a preference for hotter than expected retrieved P-T profiles. We have discussed these results in detail in Section \ref{results}.

\section{Relation between $\Delta\chi^2$ and the cross-correlation signal-to-noise} \label{app:dchi2snr}

Section~\ref{sec:optvsreal} compares SNR$_{\rm planet}$, computed from Equation~\ref{snrpl}, with $\sqrt{\Delta\chi^2}$ obtained from the likelihood of Equation~\ref{logleq}. Here we show that the two are the same quantity for a matched filter, which is why the square root rather than $\Delta\chi^2$ itself is the quantity to place beside SNR$_{\rm planet}$.
\\
\\
Setting $S = 1$ as in Section~\ref{sec:hrccs} and taking the difference between Equation~\ref{logleq} and the same expression with $S = 0$, for which $s_g^2$ and $R(s)$ both vanish,
\begin{equation}
\Delta\chi^2 = 2 \left[ \log L - \log L_{S=0} \right]
             = -N \log \left[ 1 + \frac{s_g^2 - 2R(s)}{s_f^2} \right].
\label{eq:dchi2exact}
\end{equation}
The planetary signal contributes a very small fraction of the variance of the detrended residuals, so $|s_g^2 - 2R(s)| \ll s_f^2$ and using a Taylor expansion:
\begin{equation}
\Delta\chi^2 \simeq \frac{N}{s_f^2} \left[ 2R(s) - s_g^2 \right].
\label{eq:dchi2approx}
\end{equation}
Hence, the likelihood exceeds its no-signal value only when $2R(s) > s_g^2$, that is, only when the correlation of the template with the data returns more than the variance the template itself introduces.
\\
\\
We can write the detrended residual of Equation~\ref{likelihoodterms} as the reprocessed template plus a noise term,
\begin{equation}
f(n) = a\,g(n) + \nu(n),
\label{eq:fsplit}
\end{equation}
where $a$ is the amplitude of the planetary signal relative to the template and $\nu(n)$ collects everything in the detrended residual that is not planetary in origin, principally photon noise. By construction $\nu$ has zero mean and is uncorrelated with $g$, since the template encodes only the planetary lines. Writing $\sigma_\nu^2$ for its variance, the definition of $s_f^2$ in Equation~\ref{likelihoodterms} gives
\begin{equation}
s_f^2 = a^2 s_g^2 + \sigma_\nu^2 \simeq \sigma_\nu^2 ,
\label{eq:sfnoise}
\end{equation}
the cross term vanishing in the mean and the planetary contribution being a
negligible fraction of the variance of the residuals.
\\
\\
The cross-covariance then separates into a planetary and a noise term,
\begin{equation}
R(s) = \frac{1}{N} \sum_n f(n) g(n-s) = a\,s_g^2
       + \frac{1}{N} \sum_n \nu(n) g(n-s),
\label{eq:rsplit}
\end{equation}
of which the first is the quantity of interest and the second has zero expectation. This is the decomposition used in Section~\ref{sec:optvsreal} to separate the two contributions to the single-night values of HAT-P-11 b. If the noise is uncorrelated between pixels, so that $\langle \nu(n) \nu(m) \rangle = \sigma_\nu^2 \delta_{nm}$, the variance of the second term is:
\begin{equation}
{\rm Var}\left[ R(s) \right]
  = \frac{1}{N^2} \sum_n \sigma_\nu^2\, g^2(n-s)
  = \frac{\sigma_\nu^2 s_g^2}{N}
  \simeq \frac{s_f^2 s_g^2}{N},
\label{eq:varR}
\end{equation}
where the last step uses Equation~\ref{eq:sfnoise}. The signal-to-noise with which the correlation is measured is therefore:
\begin{equation}
{\rm SNR} = \frac{a\,s_g^2}{\sqrt{s_f^2 s_g^2 / N}}
          = a \sqrt{\frac{N s_g^2}{s_f^2}} .
\label{eq:snrmatched}
\end{equation}
Substituting $\langle R(s) \rangle = a\,s_g^2$ into
Equation~\ref{eq:dchi2approx} and setting $a = 1$, which is the condition
$\log S \simeq 0$ verified in Appendix~\ref{app:logs},
\begin{equation}
\langle \Delta\chi^2 \rangle = \frac{N s_g^2}{s_f^2} = {\rm SNR}^2 ,
\end{equation}
so that $\sqrt{\Delta\chi^2}$ is the signal-to-noise of the
cross-correlation.
\\
\\
Equation~\ref{eq:snrmatched} is the classical cross-correlation detection metric, in which the peak of the cross-correlation function is divided by the standard deviation of the coefficients away from it \citep{snellen2010orbital,brogi2019retrieving}. Writing the normalised cross-correlation as $C(s) = R(s)/\sqrt{s_f^2 s_g^2}$, its expected value at the correct velocity is $\sqrt{s_g^2/s_f^2}$ and its scatter under Equation~\ref{eq:varR} is $1/\sqrt{N}$, so that $C_{\rm peak}/\sigma_C$ reproduces Equation~\ref{eq:snrmatched} identically. 
\\
\\
Equation~\ref{eq:dchi2exact} is additive across independent nights, since the likelihoods are summed in that scenario. Combining $N_{\rm t}$ transits of equal quality therefore gives $\Delta\chi^2_{\rm tot} = N_{\rm t} \Delta\chi^2_{\rm 1}$ and hence ${\rm SNR}_{\rm tot} = \sqrt{N_{\rm t}}\,{\rm SNR}_1$, which is the same $\sqrt{N}$ scaling assumed in Section~\ref{detthresh} and used in Equation~\ref{eq:nevents}. The optimistic and realistic analyses therefore co-add events according to the same rule, which is what allows the final column of Table~\ref{tab:optvsreal} to be compared with SNR$_{\rm planet}$ on a per-transit basis.
\\
\\
Finally, the step from Equation~\ref{eq:rsplit} to Equation~\ref{eq:varR} treats the $N$ unmasked pixels as uncorrelated. In case of correlation, the appropriate quantity is an effective count $N_{\rm eff} < N$. Both $\Delta\chi^2$ and ${\rm SNR}$ are reduced by the same factor $\sqrt{N/N_{\rm eff}}$, so the absolute values in Table~\ref{tab:optvsreal} are upper bounds.


\bibliography{sample701.bib}{}
\bibliographystyle{aasjournalv7}



\end{document}